\documentclass[aps,prb,reprint,superscriptaddress,longbibliography,floatfix]{revtex4-2}

\usepackage[T1]{fontenc}
\usepackage[utf8]{inputenc}
\usepackage{amsmath,amssymb,bm,mathtools}
\usepackage{graphicx}
\usepackage{braket}
\usepackage{xcolor}
\usepackage[normalem]{ulem}
\usepackage[hidelinks,bookmarksnumbered=true,unicode]{hyperref}
\graphicspath{{figures/}}
\DeclareRobustCommand{\prbAdded}[1]{#1}

\providecommand{\openone}{\mathbb{1}}

\begin{document}
\title{Tensor network study of the thermal Hall effect in the kagome antiferromagnet}

\author{Yuma Nakanishi}
\email{nakanishi.y@phys.s.u-tokyo.ac.jp}
\affiliation{Department of Physics, University of Tokyo, 7-3-1 Hongo, Bunkyo-ku, Tokyo 113-0033, Japan}
\author{Kota Ido}
\affiliation{Department of Applied Science, Graduate School of Sciences and Technology for Innovation, Yamaguchi University, 2-16-1 Tokiwadai, Ube, Yamaguchi 755-8611, Japan}
\author{Satoshi Morita}
\affiliation{Graduate School of Science and Technology, Keio University, 3-14-1 Hiyoshi, Kohoku-ku, Yokohama 223-8522, Japan}
\affiliation{Keio University Sustainable Quantum Artificial Intelligence Center (KSQAIC), Keio University, 1-4-65 Mita, Minato-ku, Tokyo 108-0073, Japan}
\author{Takahiro Misawa}
\affiliation{Institute for Solid State Physics, University of Tokyo, 5-1-5 Kashiwanoha, Kashiwa, Chiba 277-8581, Japan}
\author{Youhei Yamaji}
\affiliation{Research Center for Materials Nanoarchitectonics (MANA), National Institute for Materials Science (NIMS), 1-1 Namiki, Tsukuba, Ibaraki 305-0044, Japan}
\author{Tsuyoshi Okubo}
\affiliation{Department of Physics, Niigata University, 8050 Ikarashi 2-no-cho, Nishi-ku, Niigata 950-2181, Japan}
\affiliation{Department of Physics, University of Tokyo, 7-3-1 Hongo, Bunkyo-ku, Tokyo 113-0033, Japan}

\begin{abstract}
The spin-$1/2$ kagome antiferromagnet is a paradigmatic frustrated quantum magnet exhibiting $1/9$ and $1/3$ magnetization plateaus whose microscopic nature and low-energy excitations remain under debate. The thermal Hall effect probes charge-neutral heat carriers, but its finite-temperature behavior in these plateau states remains largely unexplored. Here, using the exponential thermal tensor renormalization group, we calculate the finite-temperature thermal Hall current of the kagome antiferromagnet with out-of-plane Dzyaloshinskii--Moriya interactions.
This method allows us to calculate the thermal Hall effect without assuming a specific ground state or quasiparticle picture. We find that the $1/9$ and $1/3$ plateaus exhibit qualitatively distinct finite-temperature behavior. In the $1/3$ plateau, the thermal Hall current remains edge localized, whereas in the $1/9$ plateau it spreads into the bulk upon cooling. This contrast is accompanied by distinct specific-heat scales.
Our results provide experimentally testable predictions for the thermodynamic properties, including the thermal Hall effect in the plateau regimes.
\end{abstract}
\maketitle

\section{Introduction}\label{sec:introduction}

Geometric frustration suppresses conventional long-range magnetic order and can stabilize unconventional quantum phases such as quantum spin liquids (QSLs) and valence-bond crystals (VBCs)~\cite{Balents2010,Broholm2020}.
A paradigmatic platform is the spin-1/2 kagome antiferromagnet (KAFM).

Under an applied magnetic field, numerical studies of the KAFM have identified  a sequence of magnetization plateaus at $1/9$, $1/3$, $5/9$, and $7/9$ of the saturation magnetization~\cite{Hida2001,Honecker2004JPCM,Cabra2005,Nishimoto2013,Capponi2013,Picot2016,Chen2018,Fang2023,He2024PRL,He2025CPL,ChengLi2025,Raikos2026}.
The possible nature of these plateau states is constrained by a generalized Lieb--Schultz--Mattis theorem~\cite{Oshikawa1997,Oshikawa2000PRL}. According to this theorem, a unique, fully gapped ground state preserving the microscopic translation symmetry can exist only if
$QS(1-m)\in\mathbb{Z}$,
where $Q$ is the number of spins in the unit cell, $S=1/2$, and $m$ is the magnetization normalized by its saturation value. For the three-site kagome unit cell, i.e. $Q=3$, $QS(1-m)$ takes an integer
value at the $1/3$ plateau, but noninteger values at the $1/9$, $5/9$,
and $7/9$ plateaus. 
Consequently, these three plateaus must involve an enlarged unit cell, topological ground-state degeneracy, or gapless excitations.

In light of these constraints, extensive studies have sought to identify
the microscopic state realized at each magnetization plateau in the
spin-$1/2$ KAFM~\cite{Hida2001,Schulenburg2002,Honecker2004JPCM,Cabra2005,Capponi2013,Nishimoto2013,Picot2016,Chen2018,Schnack2020,Fang2023,He2024PRL,Morita2024,He2025CPL,ChengLi2025,Duric2025, Nakano2010}.
In the ideal KAFM, the high-field $5/9$ and $7/9$ plateaus are comparatively well characterized in terms of localized-magnon or valence-bond-crystal physics~\cite{Schulenburg2002,Zhitomirsky2004,Capponi2013,Nishimoto2013,Picot2016,Schnack2020,Raikos2026}. By contrast, the microscopic nature of the $1/9$ and $1/3$ plateaus, namely the realized quantum state and its low-energy excitations, remains under debate.
For the $1/3$ plateau, proposed scenarios include translation-symmetry-breaking $\sqrt{3}\times\sqrt{3}$ order, often described as a magnon-crystal state characterized by singlet correlations on hexagons~\cite{Cabra2005,Chen2018,He2025CPL, Capponi2013,Nishimoto2013,Okuma2019}, as well as a competing lattice-nematic order~\cite{Picot2016}. In addition, exact-diagonalization studies have suggested an unconventional critical magnetization behavior, called the magnetization ramp~\cite{Nakano2010}. Finite-temperature studies have also shown an anomalous asymmetric melting of the $1/3$ plateau~\cite{Schnack2018,Misawa2020}.
For the $1/9$ plateau, proposed phases include a spin liquid with $\mathbb{Z}_3$ topological order~\cite{Nishimoto2013} and a chiral topological phase~\cite{He2024PRL}.
Other candidates are translation-symmetry-breaking $\sqrt{3}\times\sqrt{3}$ VBC states~\cite{Picot2016,Fang2023,Morita2024}, a $3\times3$ \textit{windmill} VBC~\cite{ChengLi2025,Raikos2026}, and a gapless chiral spin density wave scenario~\cite{Duric2025}.

On the experimental front, kagome antiferromagnets such as herbertsmithite~\cite{Helton2007,Han2012},
Zn-barlowite~\cite{Feng2017,Fu2021NatCommun},
and $\mathrm{YCu_3(OH)_{6+x}Br_{3-x}}$~\cite{Zeng2022} have been intensively studied.
High-field magnetization measurements have reported plateau features in kagome and kagome-related compounds: an extremely wide $1/3$ plateau in volborthite~\cite{Ishikawa2015}, a clear $1/3$ plateau in $\mathrm{InCu_3(OH)_6Cl_3}$~\cite{Kato2024}, and a saturation behavior attributed to the $1/3$ plateau in herbertsmithite~\cite{Okuma2020}.
More recently, high-quality $\mathrm{YCu_3(OH)_{6+x}Br_{3-x}}$ and
$\mathrm{YCu_3(OD)_{6+x}Br_{3-x}}$ ($x \simeq 0.5$) were reported to exhibit a clear $1/9$ plateau in addition to the $1/3$ plateau~\cite{Suetsugu2024,Jeon2024NatPhys,Zheng2025PRX}, motivating a quantitative characterization of thermodynamic properties in the $1/9$ and $1/3$ plateau regimes.

The transverse thermal Hall response is particularly informative in this context because it is sensitive to charge-neutral heat-carrying excitations in insulating magnets~\cite{Katsura2010PRL, Zhang2024PhysRep}.
For example, in Kitaev settings, a half-quantized response associated with Majorana fermions has been proposed and intensively pursued experimentally~\cite{Kitaev2006AnnPhys,Kasahara2018Nature,Yokoi2021Science, OkuboNasuMisawaMotome2025ThermalHallKitaev}.
For kagome magnets, a large thermal Hall signal was first observed in the ferromagnet Cu(1,3-bdc), where the observed sign changes are attributed to competing Berry curvatures of topological magnon bands~\cite{Hirschberger2015}.
For kagome antiferromagnets, thermal Hall measurements have reported finite thermal Hall conductivity in volborthite, Ca-kapellasite, and Cd-kapellasite~\cite{Watanabe2016PNAS,Doki2018PRL,Akazawa2020PRX}, whereas the corresponding signal in herbertsmithite is found to be vanishingly small within experimental resolution~\cite{Barthelemy2023PRB}.

In kagome magnets, several microscopic mechanisms have been proposed for thermal Hall transport, 
including Berry curvature of magnons in ordered kagome magnets~\cite{Mook2014PRB,Laurell2018PRB,Owerre2017PRB} or spinons in paramagnetic and spin-liquid regimes~\cite{LeeHanLee2015,Tikhonov2019PRB}, intrinsic scalar spin chirality in chiral spin states~\cite{Katsura2010PRL}, and phonon-based or magnon--phonon mechanisms~\cite{Akazawa2020PRX}.
Among these systems, the crystal symmetry of kagome copper compounds permits a nearest-neighbor Dzyaloshinskii–Moriya (DM) interaction, which provides a natural microscopic source of chirality and constitutes an important magnetic anisotropy~\cite{Elhajal2002,Cepas2008,Zorko2008}.
Its out-of-plane component can generate chiral spin correlations or Berry curvature of spin excitations, providing a route to finite transverse heat currents~\cite{Katsura2010PRL,Mook2014PRB}.
The closest plateau-focused theory treated the thermal Hall response of the $1/3$ plateau in volborthite within a trimer-based magnon picture~\cite{FurukawaMomoi2020}. At zero field, the finite-temperature thermal Hall response of a kagome chiral spin liquid stabilized by an explicit scalar-chirality term has also been computed~\cite{Maity2025PRB}. Nevertheless, the finite-temperature thermal Hall response in the $1/9$ and $1/3$ plateau regimes remains largely unexplored, leaving open how it evolves with temperature and whether it reflects the distinct plateau states.

In this work, we investigate finite-temperature thermodynamic properties, {including thermal Hall currents,} of the spin-$\tfrac{1}{2}$ KAFM with DM interaction using the exponential thermal tensor renormalization group (XTRG)~\cite{XTRG2018,XTRG2019,XTRG2020}.
This method directly represents the finite-temperature thermal density matrix and does not rely on a presumed ground state or low-energy quasiparticle picture.
We begin by computing the field-dependent magnetization curve. As a result, we identify the $1/9$ and $1/3$ plateaus in the weak out-of-plane DM region at low temperature. We then analyze the temperature dependences of {bulk magnetization, specific heat, and thermal Hall current} in both plateaus.
{Notably, thermal Hall current remains edge localized in the $1/3$ plateau, whereas in the $1/9$ plateau it spreads into the bulk as the temperature is lowered.}
This reveals qualitatively distinct finite-temperature behavior in the two plateau regimes.

To further elucidate this difference, we examine the local magnetization profiles, the spin correlations, and a more detailed analysis of the heat current.
On the present cylinder geometry, the low-temperature state of the $1/3$ plateau regime exhibits a strongly anisotropic, quasi-one-dimensional ordering tendency. By contrast, the $1/9$ plateau regime shows two successive changes upon cooling and develops a more two-dimensional correlation pattern.
{These differences in the local magnetization profiles and spin correlations are consistent with the distinct temperature dependences of the specific heat and thermal Hall current in the two plateau regimes.}
These signatures provide concrete, experimentally testable predictions for thermal-current measurements on high-quality kagome materials and help constrain competing theoretical scenarios for the $1/9$ plateau through comparison with the $1/3$ plateau.

The rest of this paper is organized as follows. \prbAdded{Section~\ref{sec:methods} introduces the model, cylinder geometry, XTRG method, and thermal Hall current formulation. Section~\ref{sec:results} identifies the magnetization-plateau regimes, examines the spatial localization of the heat current, and presents the thermodynamic and thermal Hall responses. Section~\ref{sec:discussion} discusses the physical interpretation of these contrasting behaviors through analyses of the local magnetic structure and the contributions to the heat current. It then considers the implications for kagome materials and candidate plateau states. Section~\ref{sec:conclusion} summarizes our conclusions.}

\begin{figure*}[!tbp]
  \centering
\includegraphics[width=\linewidth]{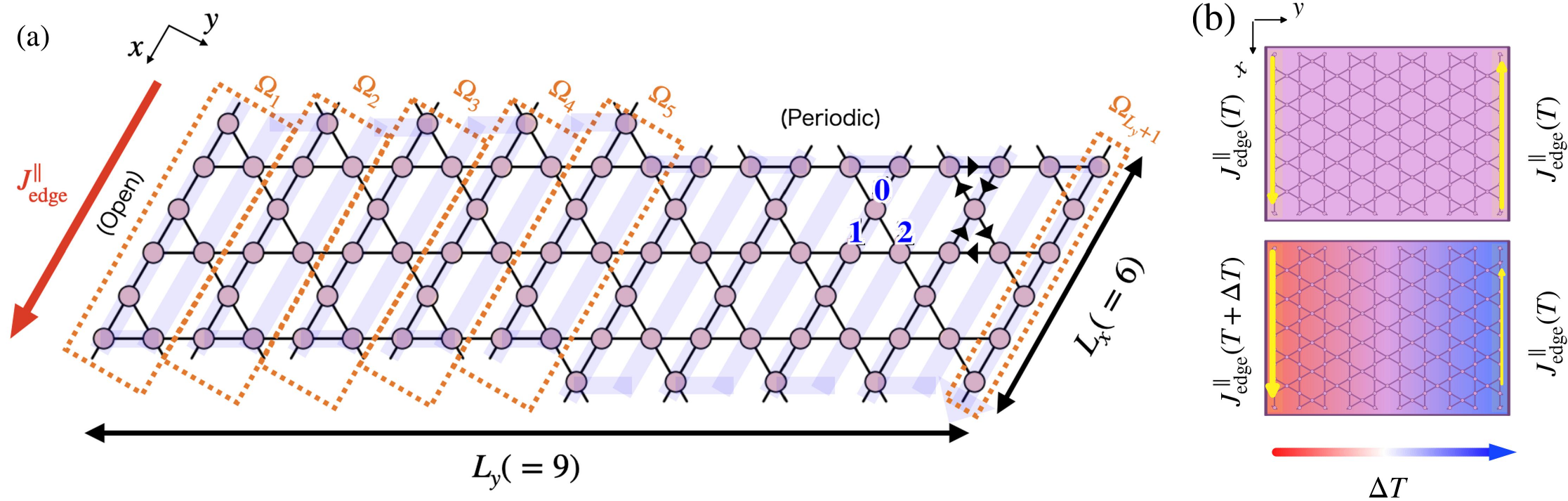}
\caption{
(a) Kagome lattice on a cylinder with periodic boundary conditions along the $x$ axis and open boundary conditions along the $y$ axis. {Here $L_x$ and $L_y$ denote the system sizes along the \(x\) and \(y\) directions, respectively; throughout this work we fix $L_x=6$, while $L_y=9$ is used for the main calculations and varied in Appendix~\ref{app:finite_size}.} The cluster contains $N=9L_y+6$ sites ($L_y\in\mathbb{N}$) and has a twofold rotation symmetry about its center. {The labels $0$, $1$, and $2$ mark the three kagome sublattices.} Black arrows denote the sign convention for the out-of-plane Dzyaloshinskii--Moriya (DM) interaction. The red arrow marks the positive direction of the edge-parallel energy-current component. Orange dashed boxes indicate the successive layers
$\Omega_l$ ($l=1,2,\ldots,L_y+1$) along the open-boundary direction. The last layer, $\Omega_{L_y+1}$, contains fewer sites than the other column regions. The blue-gray arrow shows the MPO on a one-dimensional zigzag ordering of the kagome lattice.
(b) Illustration of the thermal Hall edge-current mechanism on a kagome lattice.
(Top) \textit{Equilibrium:} at uniform temperature $T$, chiral edge energy currents flow along the two boundaries in opposite directions with equal magnitude, giving no net heat transport.
(Bottom) \textit{Nonequilibrium steady state:} a {weak temperature difference $\Delta T$} makes the left edge hotter $(T+\Delta T)$ and the right edge colder $(T)$. Since the edge energy current depends on temperature, the two boundary currents become imbalanced, resulting in a nonzero net thermal Hall current along $x$.
}
  \label{fig:magcurve}
\end{figure*}

\section{Model and methods}\label{sec:methods}

\subsection{Model and cylinder geometry}\label{sec:model}

We study the spin-$\tfrac12$ KAFM with nearest-neighbor Heisenberg exchange $J$, an out-of-plane DM coupling $D_z$, and a magnetic field $h_z$ along the $z$ axis,
\begin{align}
\hat H&=\sum_{\langle i,j\rangle}\,
\sum_{\alpha,\beta=x,y,z} J_{\alpha\beta}^{ij}\,\hat{S}_i^{\alpha}\hat{S}_j^{\beta}- h_z\sum_i \hat S_i^z \nonumber\\
&=\sum_{\langle i,j\rangle}\Bigl[
J\,\hat{\mathbf S}_i\cdot\hat{\mathbf S}_j
+ D_z\,\nu_{ij}\,(\hat S_i^x\hat S_j^y-\hat S_i^y\hat S_j^x)
\Bigr]
- h_z\sum_i \hat S_i^z .
\label{Hamiltonian}
\end{align}
In Eq.~\eqref{Hamiltonian}, $\langle i,j\rangle$ runs over the nearest-neighbor bonds in the kagome lattice (each bond counted once).
Here, $\hat{\mathbf S}_i=(\hat S_i^x,\hat S_i^y,\hat S_i^z)^T$ are spin-$\tfrac12$ operators, satisfying
$[\hat S_i^\alpha,\hat S_j^\beta]= i\,\delta_{ij}\sum_\gamma\epsilon_{\alpha\beta\gamma}\hat S_i^\gamma$. The exchange tensor $J^{ij}_{\alpha\beta}$ specifies the nearest-neighbor exchange coupling between spin components $\alpha$ and $\beta$ on the bond $\langle i,j\rangle$.
The inclusion of the out-of-plane DM coupling is motivated by experiment: nearest-neighbor DM anisotropy is a realistic perturbation in kagome copper compounds, and in representative kagome materials the out-of-plane component can play the dominant role~\cite{Zorko2008,Ohta2023,Jiang2026}.
To specify the sign of the out-of-plane DM term in Eq.~\eqref{Hamiltonian}, we assign an orientation to each nearest-neighbor bond.
We use the convention in which the arrows circulate clockwise around every up- and down-triangle; equivalently, $\nu_{ij}=+1$ if the arrow points from $i$ to $j$ and $\nu_{ij}=-1$ otherwise (hence $\nu_{ij}=-\nu_{ji}$) [black arrows in Fig.~\ref{fig:magcurve}(a)].

Throughout this paper, we use $J$ as the unit of energy; temperatures, magnetic fields, and DM couplings are therefore quoted as $T/J$, $h_z/J$, and $D_z/J$, respectively, with $k_{\mathrm B}=1$.
We adopt a cylinder geometry, with periodic boundary conditions around the circumference and open boundaries along the length.
We fix the circumference at $L_x=6$. The main calculations use $L_y=9$ in the cylinder width direction ($N=87$ sites), while the $L_y$ dependence is examined in Appendix~\ref{app:finite_size}.

To resolve spatial profiles across the cylinder, we divide it into layers $\Omega_l$ ($l=1,\ldots,L_y+1$) arranged along the open boundary direction, as indicated by the orange dashed boxes in Fig.~\ref{fig:magcurve}(a). The same figure introduces the three kagome sublattices labeled $0$, $1$, and $2$. The layer decomposition is used to define the layer-resolved current below, while the sublattice labels are used 
in the Potts diagnostic introduced \prbAdded{in Sec.~\ref{sec:potts_diagnostic}}.

\subsection{Finite-temperature tensor-network method}

\label{xtrg}

\begin{figure}[!t]
\includegraphics[width=\columnwidth]{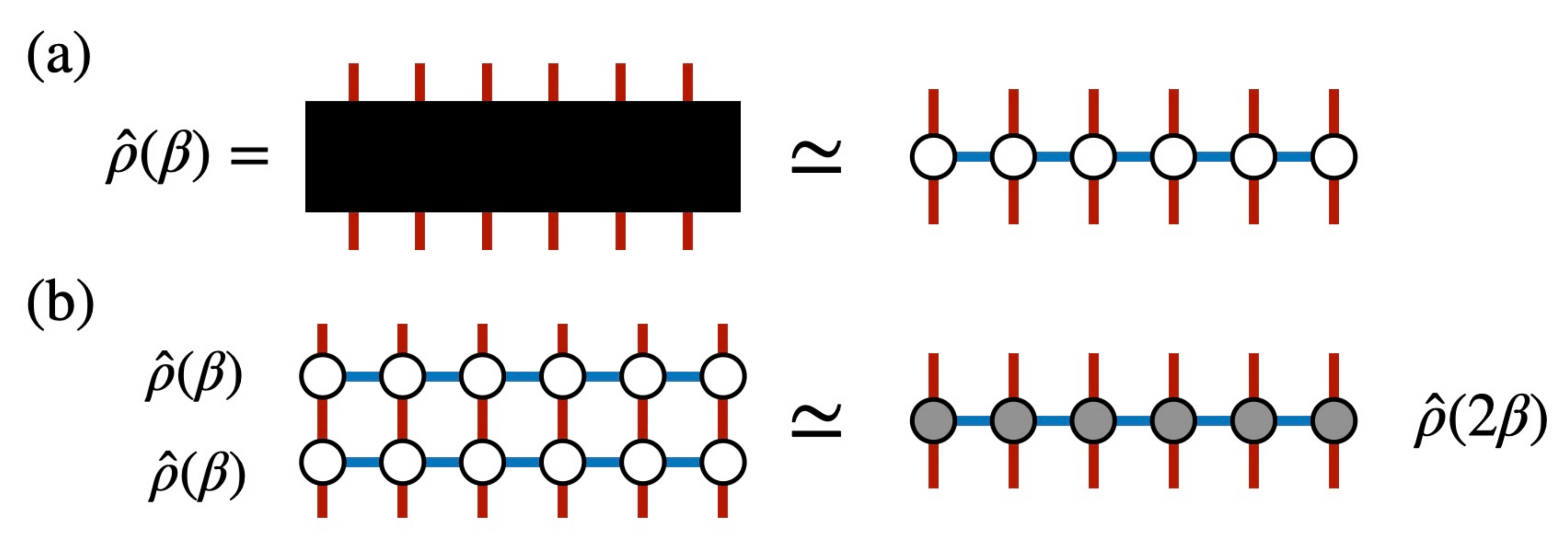}\caption{ (a) Gibbs state compressed to an MPO. (b) Exponential cooling in XTRG: $\hat{\rho}(2\beta)=\hat{\rho}(\beta)\hat{\rho}(\beta)$ followed by variational compression.}
  \label{fig:xtrg}
\end{figure}

We evaluate finite-temperature observables using XTRG~\cite{XTRG2018,XTRG2019,XTRG2020}.
We encode the Gibbs operator $\hat{\rho}(\beta)=e^{-\beta \hat{H}}$ (setting $k_{\mathrm B}=1$ so that $\beta=1/T$) as a matrix-product operator (MPO), as illustrated in Fig.~\ref{fig:xtrg}.
We map the kagome lattice to a one-dimensional chain via a zigzag site ordering, indicated by the blue-gray arrow in Fig.~\ref{fig:magcurve}(a).
We lower the temperature on a logarithmic grid by repeatedly squaring the MPO,
\begin{align}
\hat{\rho}(2\beta)\simeq \hat{\rho}(\beta)\,\hat{\rho}(\beta),
\label{eq:xtrg_square}
\end{align}
and then variationally compressing the resulting MPO after each squaring step in Eq.~\eqref{eq:xtrg_square} (Fig.~\ref{fig:xtrg}(b)).
The compression minimizes the Frobenius-norm distance between the compressed MPO and the uncompressed product operator.
In the actual optimization, this variational compression is carried out by sweeping through the MPO tensors with a two-site-update scheme analogous to finite-system DMRG~\cite{XTRG2018}.
{Unless otherwise stated, the finite-temperature XTRG data shown in the main text are obtained with the maximum MPO bond dimension $D_{\rm max}=300$.}
We verify convergence by monitoring the internal energy and comparing with DMRG in Appendix~\ref{app:A}.

We initialize the iteration at a very high temperature, $\beta_0=10^{-7}$, where a first-order expansion is sufficient,
\begin{equation}
\hat{\rho}(\beta_0)\approx \hat{\openone}-\beta_0 \hat{H},
\label{eq:rho_init}
\end{equation}
since the neglected terms in Eq.~\eqref{eq:rho_init} are $\mathcal{O}(\beta_0^2)$.
The inverse temperature is then doubled at each step, $\beta_n=2^n\beta_0$.

The thermal expectation value of an observable $\hat{O}$ is evaluated as
\begin{equation}
\langle \hat{O}\rangle_T= \frac{\mathrm{Tr}\!\left[\hat{\rho}(\beta)\hat{O}\right]} {\mathrm{Tr}\!\left[\hat{\rho}(\beta)\right]},
\label{eq:thermal_average}
\end{equation}
with Gibbs thermal state $\hat{\rho}(\beta)$ at inverse temperature $\beta=1/T$.

\subsection{Thermal Hall current and conductivity}\label{sec:thermal_hall}

Although thermal transport is inherently a nonequilibrium phenomenon, an edge-current formulation can connect equilibrium Gibbs states to the thermal Hall current when the bulk is thermally insulating and the energy current is localized near the edges.
As illustrated in Fig.~\ref{fig:magcurve}(b), at a uniform temperature $T$, the two counter-propagating edge currents have the same magnitude.
When a weak temperature difference $\Delta T$ is applied, the two edges are locally equilibrated at slightly different temperatures, so the boundary currents become imbalanced.
This imbalance produces a net thermal Hall current along $x$.
In such an edge-localized regime, the linear-response relation reads
\begin{equation}
\label{eq:edge_linear_response}
\Delta J^\parallel_{\rm edge} = J^\parallel_{\rm edge}(T+\Delta T)-J^\parallel_{\rm edge}(T) \propto \kappa_{xy}\, \Delta T.
\end{equation}
Equation~\eqref{eq:edge_linear_response} motivates extracting the thermal Hall response from the temperature dependence of the equilibrium edge current.

\begin{figure}[!tbp]
  \centering
\includegraphics[width=0.82\linewidth]{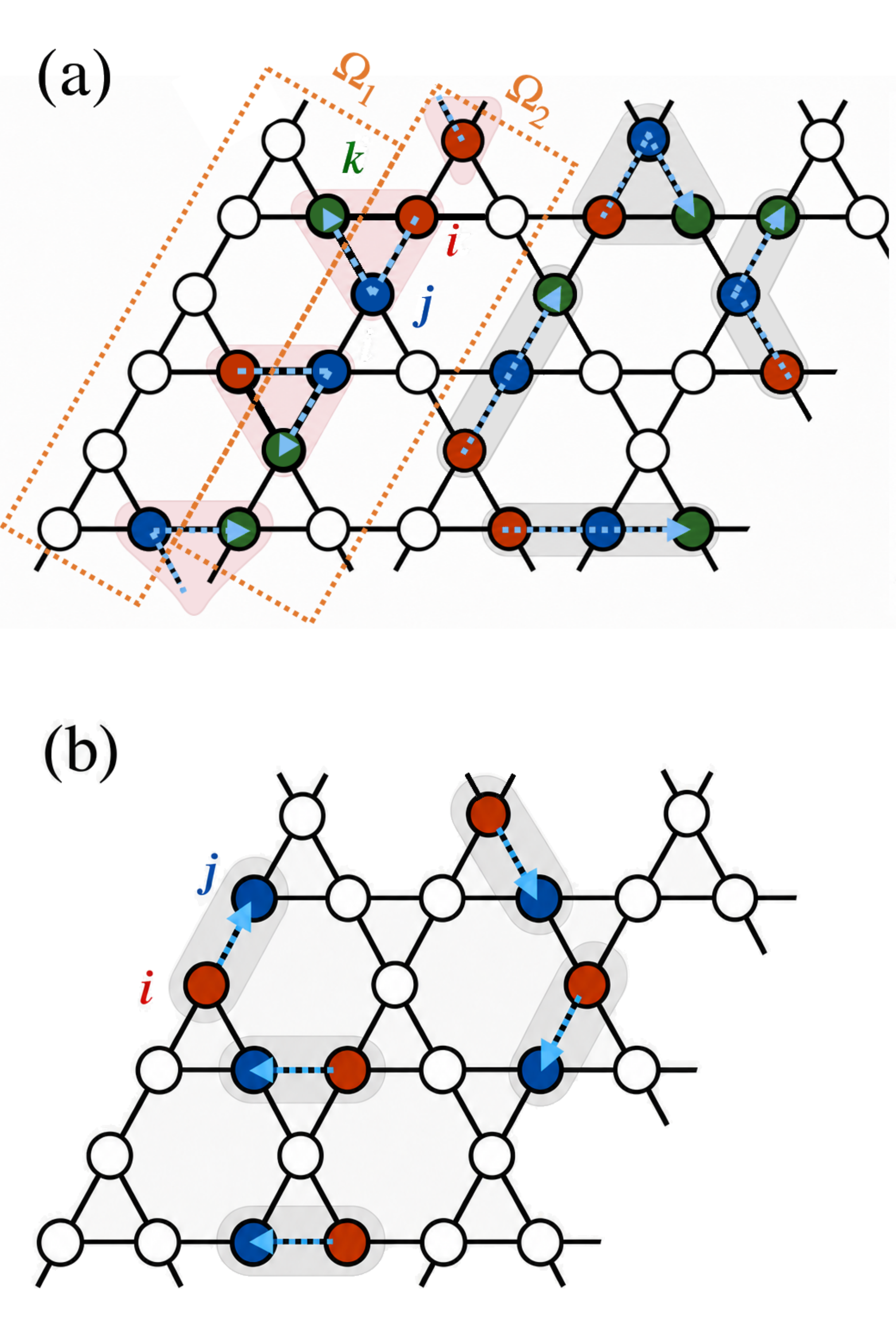}
\caption{ Schematic illustration of the local terms entering the energy-current operator.
Red, blue, and green sites denote the sites labeled by $i$, $j$, and $k$, respectively,
throughout both panels.
(a) Three-spin terms $\hat{L}_{ijk}$ are defined on pairs of connected nearest-neighbor
bonds, $\langle i,j\rangle$ and $\langle j,k\rangle$.
(b) Two-spin terms $\hat{M}_{ij}$ are defined on a single nearest-neighbor bond
$\langle i,j\rangle$.
The shaded regions highlight the sites associated with each local term, and the cyan
arrows indicate the ordered bonds used to label the local terms.
The pink shaded regions in panel (a) denote terms whose midpoint
$(\mathbf{r}_i+\mathbf{r}_k)/2$ lies in $\Omega_2$ but is assigned to $\Omega_1$.
}
  \label{fig:LM}
\end{figure}

In the following, we describe how the edge current is evaluated on the kagome lattice.
We begin by defining the energy polarization from the local Hamiltonian terms~\eqref{Hamiltonian} as~\cite{OkuboNasuMisawaMotome2025ThermalHallKitaev, NasuYoshitakeMotome2017ThermalTransportKitaev, Katsura2010PRL}
\begin{align}
\label{PE}
\hat{\bm{P}}_E
&= \sum_{\langle i,j\rangle}\frac{\bm{r}_i+\bm{r}_j}{2}\,
\sum_{\alpha,\beta=x,y,z} J_{\alpha\beta}^{ij}\,\hat{S}_i^{\alpha}\hat{S}_j^{\beta}
- h_z\sum_{i}\bm{r}_i\,\hat{S}_i^{z},
\end{align}
where $\bm{r}_i$ is the position of the site $i$. Using the commutator between the Hamiltonian~\eqref{Hamiltonian} and $\hat{\bm{P}}_E$~\eqref{PE}, the energy-current operator $\hat{\bm{J}}_E$ is obtained as
\begin{align}
\label{JE}
\hat{\bm{J}}_E = i[\hat{H},\hat{\bm{P}}_E]
=  \sum_{\langle i,j,k\rangle} \frac{\bm{r}_k-\bm{r}_i}{2}\, \hat{L}_{ijk}
+ \sum_{\langle i,j\rangle} \frac{\bm{r}_j-\bm{r}_i}{2}\, \hat{M}_{ij},
\end{align}
where $\langle i,j,k\rangle$ represents three neighboring sites consisting of two nearest-neighbor pairs $\langle i,j\rangle$ and $\langle j,k\rangle$ connected at site $j$. 
{The operators $\hat{L}_{ijk}$ and $\hat{M}_{ij}$ represent the three-spin and two-spin contributions, respectively. Explicitly,
\begin{align}
\hat{L}_{ijk}
&=
\sum_{\alpha,\beta,\mu,\nu,\gamma}
J_{\alpha\beta}^{ij}J_{\mu\nu}^{jk}
\epsilon_{\mu\beta\gamma}\,
\hat S_i^\alpha \hat S_j^\gamma \hat S_k^\nu,
\label{eq:Lijk}
\\
\hat{M}_{ij}
&=
h_z\sum_{\alpha,\beta,\gamma}
J_{\alpha\beta}^{ij}
\left(
\epsilon_{\beta z\gamma}\,
\hat S_i^\alpha \hat S_j^\gamma
-
\epsilon_{\alpha z\gamma}\,
\hat S_i^\gamma \hat S_j^\beta
\right).
\label{eq:Mij}
\end{align}
where $\epsilon_{\alpha\beta\gamma}$ is the completely antisymmetric tensor arising from the spin commutation relations. }
Figure~\ref{fig:LM} illustrates representative three-spin $\hat{L}_{ijk}$ and two-spin $\hat{M}_{ij}$ terms in Eqs.~\eqref{eq:Lijk} and~\eqref{eq:Mij}, respectively.
The three-spin term $\hat{L}_{ijk}$ is supported on two connected nearest-neighbor bonds, $\langle i,j\rangle$ and $\langle j,k\rangle$, whereas the two-spin term $\hat{M}_{ij}$ is supported on a single nearest-neighbor bond, $\langle i,j\rangle$.
We note that both contributions vanish identically for $D_z=0$.
In this case, since the Hamiltonian~\eqref{Hamiltonian} is real in the
$\hat{S}^z$ basis even at finite $h_z$, the thermal expectation values of the
purely imaginary Hermitian operators $\hat{L}_{ijk}$ and $\hat{M}_{ij}$
vanish, i.e., $\langle\hat{L}_{ijk}\rangle_T=\langle\hat{M}_{ij}\rangle_T=0$.
The equilibrium heat current is thus induced by a finite $D_z$.

We define the layer-resolved energy current along the $x$ direction by
assigning each local current contribution to one of the layers
$\Omega_l$.
For a three-spin contribution $\hat{L}_{ijk}$, where the bonds $\langle i,j\rangle$ and $\langle j,k\rangle$ share the site $j$, we assign it to the $l$-th layer when $(\bm r_i+\bm r_k)/2\in\Omega_l$.
 The only exception is for the triangular three-spin term \(\hat L_{ijk}\) shown in the pink shaded regions of Fig.~\ref{fig:LM}, when it crosses the boundary between \(\Omega_l\) and \(\Omega_{l+1}\); in this case, even if the midpoint \((\mathbf r_i+\mathbf r_k)/2\) lies in \(\Omega_{l+1}\), we assign the contribution to the lower-index layer \(\Omega_l\).
For a two-spin contribution $\hat{M}_{ij}$, we assign it to the $l$-th line when $(\bm r_i+\bm r_j)/2\in\Omega_l$.
We denote these assignments by $\langle i,j,k\rangle\to l$ and $\langle i,j\rangle\to l$, respectively.
With this convention,
\begin{align}
\label{Jl}
J_{l}^\parallel(T)
&=\sum_{\langle i,j,k\rangle\to l}
\frac{(\bm{r}_k-\bm{r}_i)\cdot{\bf e}_x}{2}\,
\braket{\hat{L}_{ijk}}_T \nonumber\\
&\quad
+\sum_{\langle i,j\rangle\to l}
\frac{(\bm{r}_j-\bm{r}_i)\cdot{\bf e}_x}{2}\,
\braket{\hat{M}_{ij}}_T \nonumber\\
&=J^\parallel_{L,l}(T)+J^\parallel_{M,l}(T),
\end{align}
where $J^\parallel_{L,l}$ and $J^\parallel_{M,l}$ denote the
three-spin and two-spin contributions to the energy current,
respectively. 
The vector ${\bf e}_x$ is the unit vector along the periodic direction.
We take the leftmost layer, $\Omega_1$, as the edge layer and introduce the edge-current-derived quantity:
\begin{equation}
\label{kxy}
\tilde{\kappa}_{xy}(T)=
\frac{1}{L_x}\frac{dJ_1^\parallel(T)}{dT}.
\end{equation}
When the bulk is thermally insulating and the energy current is localized near the open edges, $\tilde{\kappa}_{xy}$ can be interpreted as an estimate of the thermal Hall conductivity $\kappa_{xy}$~\cite{Tang2019}.
This edge-current estimate is consistent with the edge-current formulation of the magnetization-corrected Kubo--Luttinger thermal Hall response~\cite{Qin2011PRL}  and with the corresponding formulation for bosonic magnon systems~\cite{Matsumoto2011PRB}.

\section{Results}\label{sec:results}

\begin{figure}[!tbp]
  \centering
\includegraphics[width=0.90\linewidth]{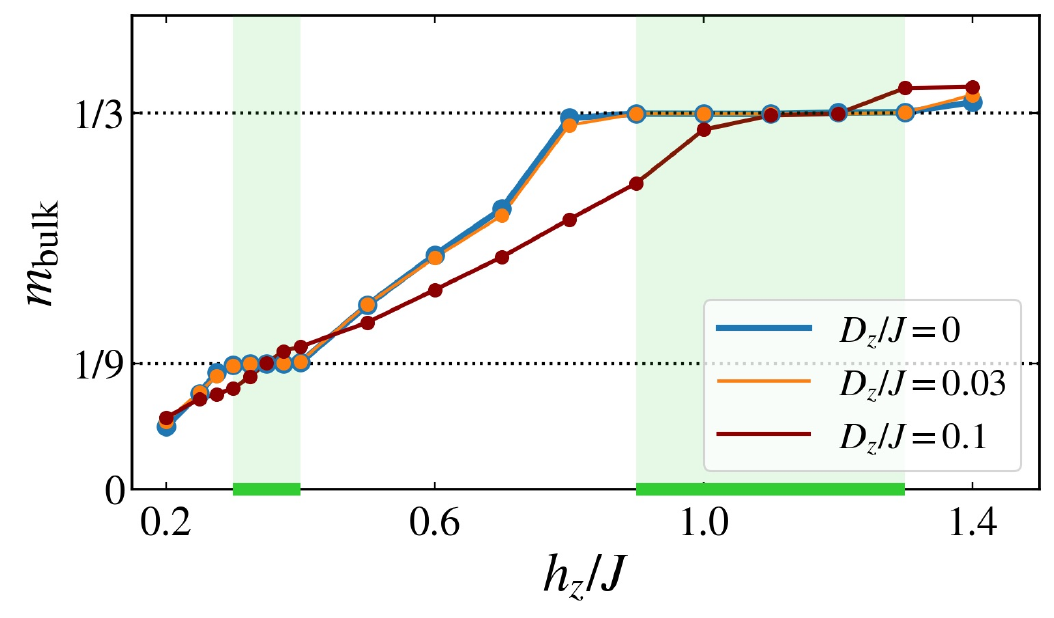}
\caption{ 
Normalized bulk magnetization $m_{\rm bulk}$ versus magnetic field $h_z/J$ for several DM couplings $D_z/J$ with $L_y=9$ and $T/J\simeq 0.01$. For $D_z/J \lesssim 0.03$, the $1/9$ and $1/3$ magnetization plateaus persist in the field windows indicated by the shaded regions, namely $0.3 \lesssim h_z/J \lesssim 0.4$ and $0.9 \lesssim h_z/J \lesssim 1.3$, respectively. To suppress boundary effects, $m_{\rm bulk}$ is computed by averaging the local magnetization over all sites in the layers
$\Omega_l$ with $l=2,\ldots,L_y-1$.
}
  \label{cartoon}
\end{figure}

\subsection{Magnetization plateaus}\label{sec:magnetization}

Figure~\ref{cartoon} shows the normalized bulk magnetization at $T/J \sim 0.01$ as a function of the field $h_z/J$ for $D_z/J=0,\ 0.03$, and $0.1$. 
Using Eq.~\eqref{eq:thermal_average}, we compute the uniform magnetization
$M=\left\langle \sum_i \hat{S}_i^z\right\rangle_T$.

The normalized magnetization is defined by 
\begin{align}
m=M/M_{\rm sat}.
\label{mm}
\end{align}
In Eq.~\eqref{mm}, $M_{\rm sat}$ is the saturation magnetization; for spin-$\tfrac12$ it is given by $M_{\rm sat}= N/2$, with $N$ the number of sites.

To suppress boundary effects inherent to the open cylinder geometry, we analyze the bulk magnetization $m_{\rm bulk}$, obtained by averaging the local magnetization over all sites in the layers
$\Omega_l$ with $l=2,\ldots,L_y-1$.
In the weak-DM regime $D_z/J\lesssim 0.03$, the magnetization curve exhibits clear $1/9$ and $1/3$ plateaus.
By contrast, for a larger DM coupling, e.g., $D_z/J= 0.1$, the $1/9$ plateau is no longer observed.

We therefore fix $D_z/J=0.03$ in what follows to investigate and compare thermal Hall edge currents in and around the $1/9$ and $1/3$ plateau regimes.
We remark that, in the absence of DM interaction, our XTRG magnetization curve is consistent with the grand-canonical DMRG results of Ref.~\cite{Nishimoto2013}. 
In Appendix~\ref{app:finite_size}, we present the $L_y$ dependence of the normalized magnetization~\eqref{mm}.

\begin{figure}[!tbp]
  \centering
\includegraphics[width=0.98\linewidth]{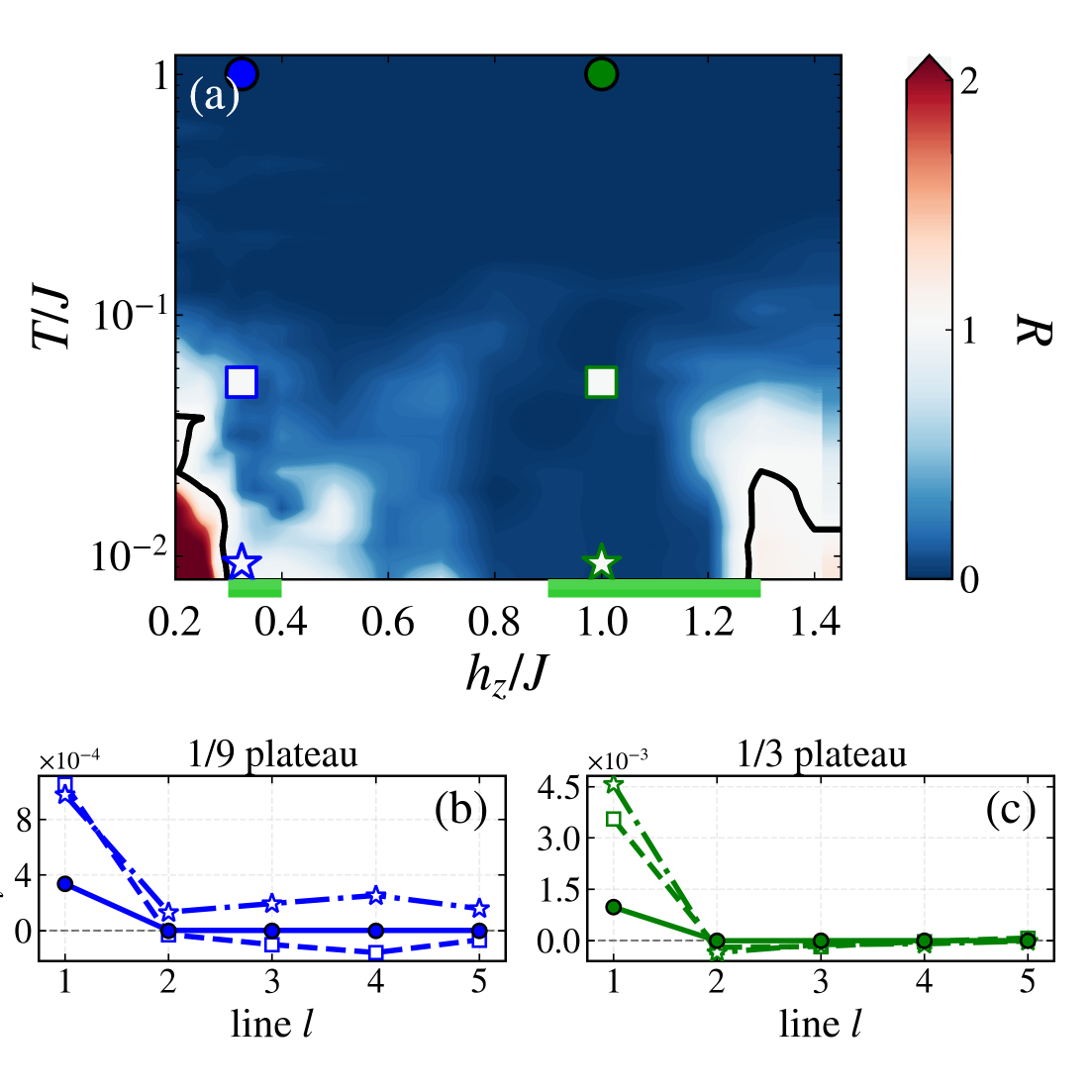}
\caption{
(a) Map of the localization ratio $R$ defined in Eq.~\eqref{eq:line_current_ratio} at $D_z/J=0.03$.
The black contour denotes $R=1$, and the green bars mark the field windows of the $1/9$ and $1/3$ magnetization plateaus.
The blue and green markers indicate representative points in the $1/9$ and $1/3$ plateau regimes, respectively, at $h_z/J=0.325$ and $1$.
Circles, squares, and stars denote representative temperatures around $T/J\simeq1$, $0.05$, and $0.01$, respectively.
(b,c) Layer-resolved total current $J_l^\parallel/L_x$ for $l=1,\ldots,5$ at the same three temperatures in each plateau.
}
\label{fig:line1_ratio_map}
\end{figure}

\subsection{Layer-resolved current and edge localization}\label{sec:localization}

To quantify the edge localization of the energy current, we define
\begin{equation}
\label{eq:line_current_ratio}
R(T,h_z)=
\frac{\sum_{l=2}^{(L_y+1)/2}
\left|J_l^\parallel(T,h_z)\right|}
{\left|J_1^\parallel(T,h_z)\right|}.
\end{equation}
Because the current-magnitude profiles on the two halves of the cylinder are related by the twofold rotation symmetry, we sum only from the left edge to the cylinder center so that $R$ measures the inward spreading from a single edge.
An edge-localized current profile is characterized by a rapid suppression of the current away from the boundary and negligible contributions from the inner layers. On the present finite cylinder, $R$ provides an operational measure of this localization. Specifically, $R\ll1$ indicates a strongly edge-localized current profile. In this work, only in this regime do we regard $\tilde\kappa_{xy}$ as an estimate of $\kappa_{xy}$ within the present edge-current analysis. Although $R\lesssim1$ indicates that the edge-layer current is comparable to or larger than the combined magnitude of the inner-layer currents, this relation alone is not sufficient to justify such an interpretation. For $R\gtrsim1$, the inner-layer contribution becomes appreciable, and the current is no longer sharply confined to the edge. 

Figure~\ref{fig:line1_ratio_map}(a) shows $R$ for $D_z/J=0.03$. Over a broad field range, $R\ll1$ down to approximately $T/J\simeq10^{-1}$, whereas at lower temperatures it becomes strongly dependent on the magnetic field. In the $1/3$ plateau, $R\ll1$ throughout the temperature window shown, indicating a strongly edge-localized current profile. In the $1/9$ plateau, by contrast, $R$ increases toward values of order unity or larger upon cooling, indicating that the current extends appreciably into the inner layers. A similar localization analysis for the larger DM coupling $D_z/J=0.1$ is shown in Appendix~\ref{app:C}.

Figures~\ref{fig:line1_ratio_map}(b) and (c) show representative
layer-current profiles illustrating this contrast.
In the $1/3$ plateau, the profile remains dominated by the edge layer throughout the temperatures shown.
In the $1/9$ plateau, cooling redistributes the current toward the inner layers; this inner-layer contribution then becomes comparable to the edge-layer current, and finite current persists on deeper lines.
We note, however, that at low temperature the summed magnitude of the inner-layer currents is of the same order in the $1/9$ and $1/3$ plateaus, but the edge-layer current is much larger in the $1/3$ plateau.

The criterion $R\ll1$ is satisfied in the higher-temperature region $T/J\gtrsim10^{-1}$ and throughout the $1/3$ plateau, but not generally at lower temperatures outside this plateau. Accordingly, $\tilde{\kappa}_{xy}$ provides an estimate of $\kappa_{xy}$ in the former regimes, whereas this interpretation is less well justified in the latter. In the $1/9$ plateau, although $J_1^\parallel$ remains the largest individual layer current, the combined inner-layer contribution becomes comparable to $J_1^\parallel$ at low temperatures. This inner-layer contribution may reflect gapless bulk excitations associated with the proposed gapless chiral spin-density-wave scenario~\cite{Duric2025}.

\begin{figure}[!tbp]
  \centering
\makebox[\linewidth][c]{\hspace*{-0.04\linewidth}\includegraphics[width=1.00\linewidth]{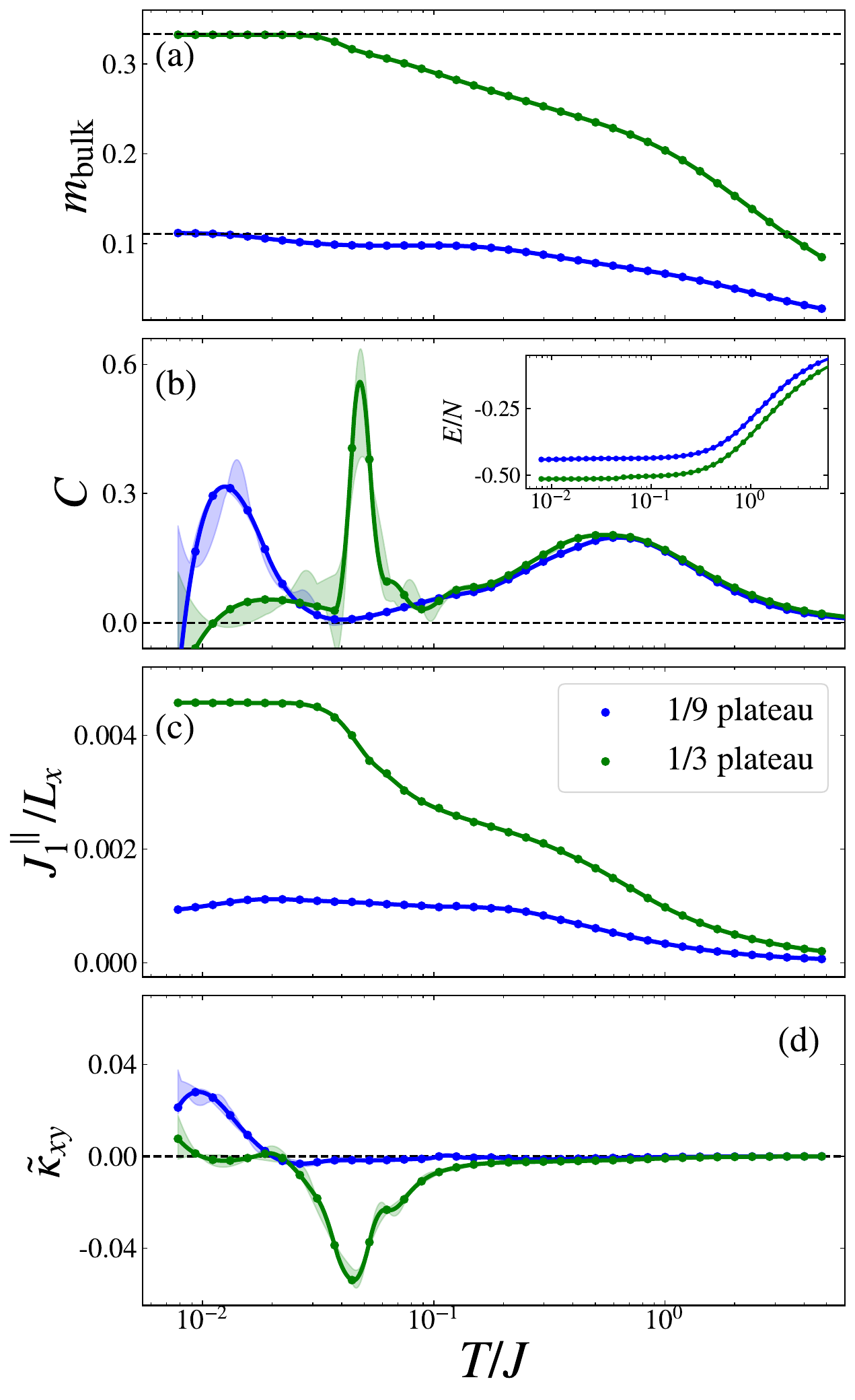}}
\caption{ 
Temperature dependence of (a) the normalized bulk magnetization $m_{\rm bulk}$, (b) the specific heat $C$, (c) the first-layer current $J_1^\parallel/L_x$, and (d) $\tilde{\kappa}_{xy}$ defined in Eq.~\eqref{kxy} at $D_z/J=0.03$. Results are shown for two magnetic fields, $h_z/J=0.325$ (blue; $1/9$ plateau) and $h_z/J=1$ (green; $1/3$ plateau). 
The inset in Fig.~\ref{fig:kxy_edge_plateaux}(b) shows the internal energy per site $E/N$. 
The curves in Fig.~\ref{fig:kxy_edge_plateaux}(b) and (d) show the temperature derivatives of the fitted $E/N$ and $J_1^\parallel/L_x$, respectively.
The shaded regions indicate the variation under the spline-smoothing procedure described in Appendix~\ref{app:spline}.
}
\label{fig:kxy_edge_plateaux}
\end{figure}

\begin{figure}[!tbp]
  \centering
\includegraphics[width=0.94\linewidth]{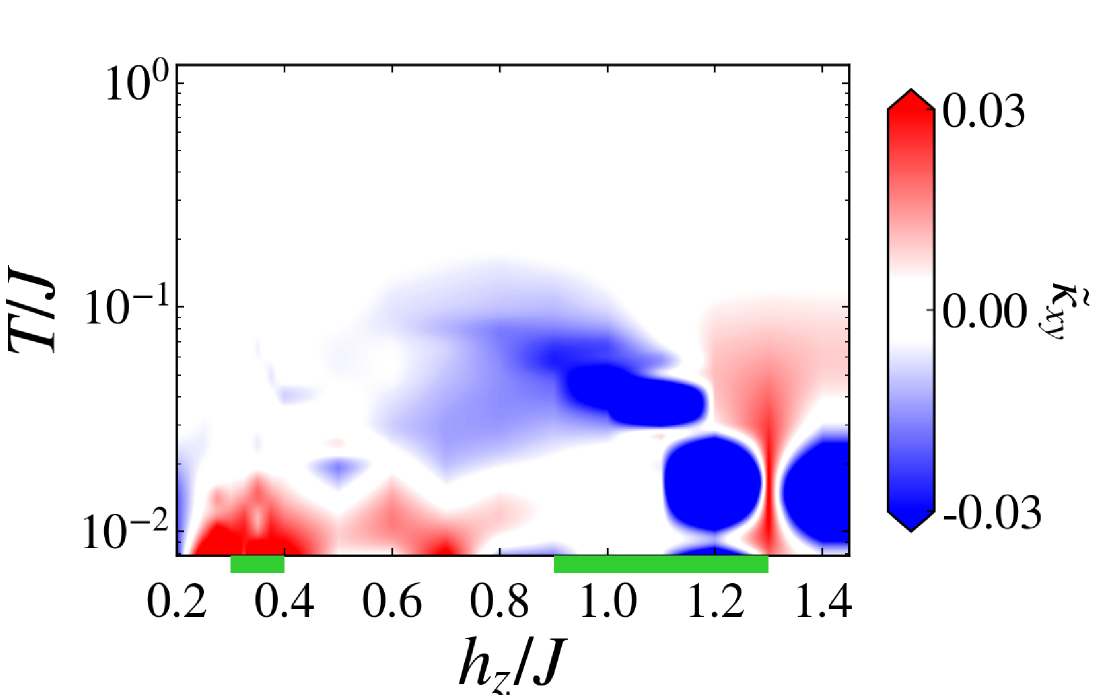}
\caption{ Color map of $\tilde{\kappa}_{xy}$ defined in Eq.~\eqref{kxy} as a function of temperature $T$ and magnetic field $h_z/J$ at $D_z/J=0.03$. The color encodes the magnitude and sign of $\tilde{\kappa}_{xy}$ (red: positive, blue: negative, white: small magnitude). The green bars at the bottom mark the approximate $1/9$ and $1/3$ plateau windows, $0.3\lesssim h_z/J\lesssim0.4$ and $0.9\lesssim h_z/J\lesssim1.3$, respectively. }
\label{fig:kappa_map_Dz003}
\end{figure}

\subsection{Thermodynamic and thermal Hall responses}\label{sec:thermal_response}

Figure~\ref{fig:kxy_edge_plateaux} summarizes the temperature dependence of the bulk magnetization,  the specific heat $C$, the first-line current $J_1^\parallel/L_x$, and its temperature derivative $\tilde{\kappa}_{xy}$ defined in Eq.~\eqref{kxy} at $D_z/J=0.03$ for two representative fields: the $1/9$ plateau ($h_z/J=0.325$) and the $1/3$ plateau ($h_z/J=1$).
The specific heat is defined per site as
\begin{equation}
C(T)=\frac{1}{N}\frac{\partial \langle \hat{H}\rangle_T}{\partial T}.
\label{eq:specific_heat}
\end{equation}
Figure~\ref{fig:kxy_edge_plateaux}(a) shows that the bulk magnetization approaches the corresponding plateau value upon cooling in both cases.
{These two plateaus show distinct temperature dependences of magnetization:}
in the $1/3$ plateau, the bulk magnetization evolves rather smoothly toward $1/3$ {upon cooling}, whereas in the $1/9$ plateau it first develops an intermediate-temperature shoulder and then approaches the $1/9$ value only upon further cooling.

Figure~\ref{fig:kxy_edge_plateaux}(b) shows the temperature dependence of the specific heat $C$ on the two plateaus. A detailed analysis of the magnetic-field dependence is given in Appendix~\ref{app:D}.
Upon cooling from high temperatures, the specific-heat curves are initially broadly similar in the two plateau regimes, but clear differences emerge in the low-temperature region.
In particular, the dominant low-temperature peak appears at markedly different stages of the cooling process: in the $1/9$ plateau, $C(T)$ develops pronounced low-$T$ features around $T/J\sim 10^{-2}$, while in the $1/3$ plateau the dominant peak is already encountered at a higher temperature scale, around $T/J\simeq5\times10^{-2}$, and is noticeably sharper.
This indicates that the low-energy thermal excitations are governed by different characteristic energy scales in the two plateau states. Notably, the temperature range over which the bulk magnetization approaches the plateau value roughly coincides with that of the specific-heat peak.
We discuss the possible origin of this dominant $1/3$-plateau-specific-heat peak \prbAdded{in Sec.~\ref{sec:potts_diagnostic}}.

Figure~\ref{fig:kxy_edge_plateaux}(c) shows the corresponding first-line current $J_1^{\parallel}(T)/L_x$, and Fig.~\ref{fig:kxy_edge_plateaux}(d) shows its temperature derivative $\tilde{\kappa}_{xy}$ defined in Eq.~\eqref{kxy}. At the $1/3$-plateau field, $J_1^{\parallel}/L_x$ increases as $T$ is lowered, but once the bulk magnetization is close to the $1/3$ plateau value the current is almost unchanged. Since $\tilde{\kappa}_{xy}$ is the derivative with respect to $T$, this increase upon cooling appears as the negative feature in Fig.~\ref{fig:kxy_edge_plateaux}(d). At the $1/9$-plateau field, the current first increases only weakly upon cooling and then decreases toward the lowest temperatures, which corresponds to the positive low-temperature response in $\tilde{\kappa}_{xy}$.

Figure~\ref{fig:kappa_map_Dz003} presents a color map of $\tilde{\kappa}_{xy}$ as a function of $T$ and $h_z/J$ at $D_z/J=0.03$.
Within the $1/9$ magnetization-plateau window, $\tilde{\kappa}_{xy}$ shows a similar low-temperature behavior across the whole window, characterized by a positive low-temperature feature. In the $1/3$ plateau window, by contrast, the behavior is not uniform: the negative region is most pronounced for $1.0\lesssim h_z/J\lesssim1.2$, becomes weaker near $h_z/J\simeq0.9$, and is almost absent near the upper edge around $h_z/J\simeq1.3$.

\section{\texorpdfstring{\prbAdded{Discussion}}{Discussion}}\label{sec:discussion}

\prbAdded{We now discuss how the contrasting specific-heat and heat-current behavior relates to the microscopic properties of the two plateau regimes.}

\begin{figure*}[!tbp]
\centering  \includegraphics[width=\linewidth]{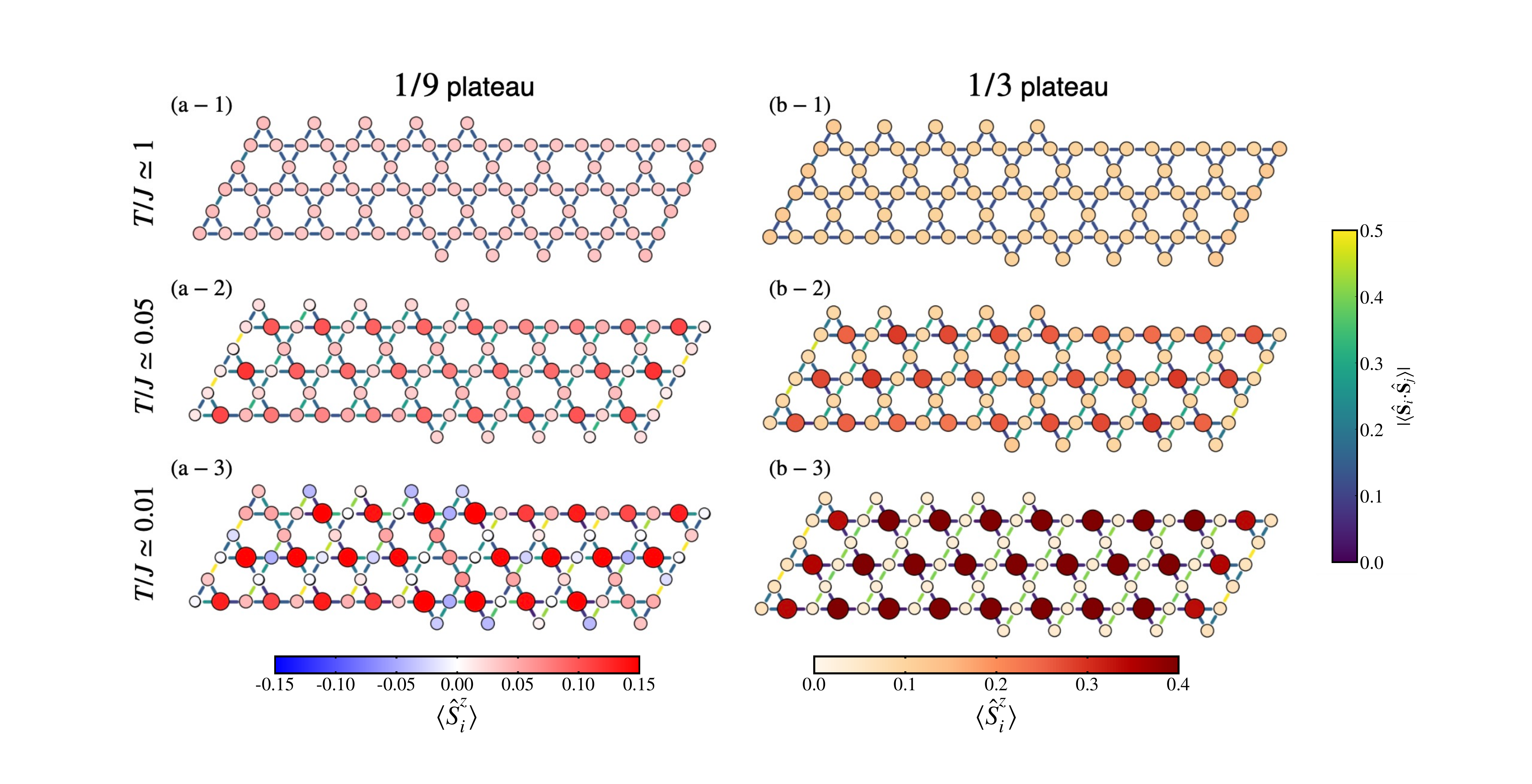}
  \caption{ 
Temperature dependence of the site-resolved local magnetization and nearest-neighbor correlations in the $1/9$ and $1/3$ magnetization plateaus with $D_z/J=0.03$. Figures~\ref{fig:temp_evolution}(a-1)--(a-3) and \ref{fig:temp_evolution}(b-1)--(b-3) show maps of {local magnetization} $\langle \hat{S}_i^z\rangle_T$ on the cylinder at $T/J\simeq1$, $0.05$, and $0.01$ (top to bottom). Circle color (and size) encode the {local magnetization} $\langle \hat{S}_i^z\rangle_T$: a signed scale is used for the $1/9$ plateau (red/blue for positive/negative values), whereas a nonnegative scale is used for the $1/3$ plateau (color bars below). Nearest-neighbor kagome bonds are drawn and colored by $|\langle \hat{\mathbf S}_i\!\cdot\!\hat{\mathbf S}_j\rangle_T|$ (right color bar). The nearest-neighbor correlations satisfy $\langle \hat{\mathbf S}_i\!\cdot\!\hat{\mathbf S}_j\rangle_T\leq0$ on all bonds.
}
\label{fig:temp_evolution}
\end{figure*}

\subsection{Local magnetization profiles and spin correlations}\label{sec:local_correlations}

To clarify the microscopic differences between the two plateau regimes, we next analyze real-space profiles of the local magnetization $\langle \hat{S}_i^z\rangle_T$ together with the strength of the nearest-neighbor correlations $|\langle \hat{\mathbf{S}}_i\!\cdot\!\hat{\mathbf{S}}_j\rangle_T|$ at representative fields inside the two plateau regimes (Fig.~\ref{fig:temp_evolution}). Circles represent $\langle \hat{S}_i^z\rangle_T$, whereas bonds are colored according to $|\langle \hat{\mathbf{S}}_i\!\cdot\!\hat{\mathbf{S}}_j\rangle_T|$ for the representative temperatures $T/J\simeq 1$, $0.05$, and $0.01$.

Figure~\ref{fig:temp_evolution}~(a-1) shows that at high temperature ($T/J\simeq 1$) the $1/9$ plateau has a nearly uniform local magnetization profile, with weak, essentially featureless bond correlations. Upon cooling to an intermediate temperature ($T/J\simeq 0.05$), a first qualitative change occurs: the local magnetization profile becomes clearly nonuniform. This indicates that the local magnetization starts to develop a spatial modulation within the plateau, while the nearest-neighbor correlations start to differentiate between inequivalent bonds (Fig.~\ref{fig:temp_evolution}~(a-2)). A further decrease to low temperature ($T/J\simeq 0.01$) triggers a second distinct restructuring. In particular, the low-temperature local magnetization pattern includes negative local magnetizations at selected sites, accompanied by strongly enhanced local moments and a pronounced inhomogeneous distribution of $|\langle \hat{\mathbf S}_i\!\cdot\!\hat{\mathbf S}_j\rangle_T|$ (Fig.~\ref{fig:temp_evolution}~(a-3)). These real-space maps in Figs.~\ref{fig:temp_evolution}(a-1)--(a-3) indicate two successive changes in the $1/9$ plateau upon cooling.

As shown in Fig.~\ref{fig:temp_evolution}(b-1)--(b-3), the $1/3$ plateau shows a different low-temperature behavior from the $1/9$ plateau. The temperature dependence is broadly similar to that in the $1/9$ plateau region down to the intermediate-temperature regime. However, at the lowest temperature $T/J\simeq 0.01$, the spin--spin correlations $|\langle \hat{\bm S}_i\!\cdot\!\hat{\bm S}_j\rangle_T|$ become strongly anisotropic.
At the $1/3$ plateau, the low-temperature correlation pattern on the present cylinder geometry is strongly anisotropic: correlations are enhanced along the edge-parallel direction, while they remain much weaker across the cylinder. We therefore refer to this finite-cylinder feature as a quasi-one-dimensional ordering tendency, rather than as evidence for a two-dimensional thermodynamic ordered phase.
By contrast, in and around the $1/9$ plateau, $|\langle \hat{\bm S}_i\!\cdot\!\hat{\bm S}_j\rangle_T|$ remains appreciable in both directions with no such pronounced anisotropy, indicating a more two-dimensional spread of correlations.
This difference in how the real-space correlations develop is correlated with, and may contribute to, the different temperature scales of the specific-heat peaks in the two plateau regimes.
Similar behavior is also found in the scalar spin chirality, as discussed in Appendix~\ref{app:E}.

\begin{figure}[!tbp]
  \centering
\includegraphics[width=0.86\linewidth]{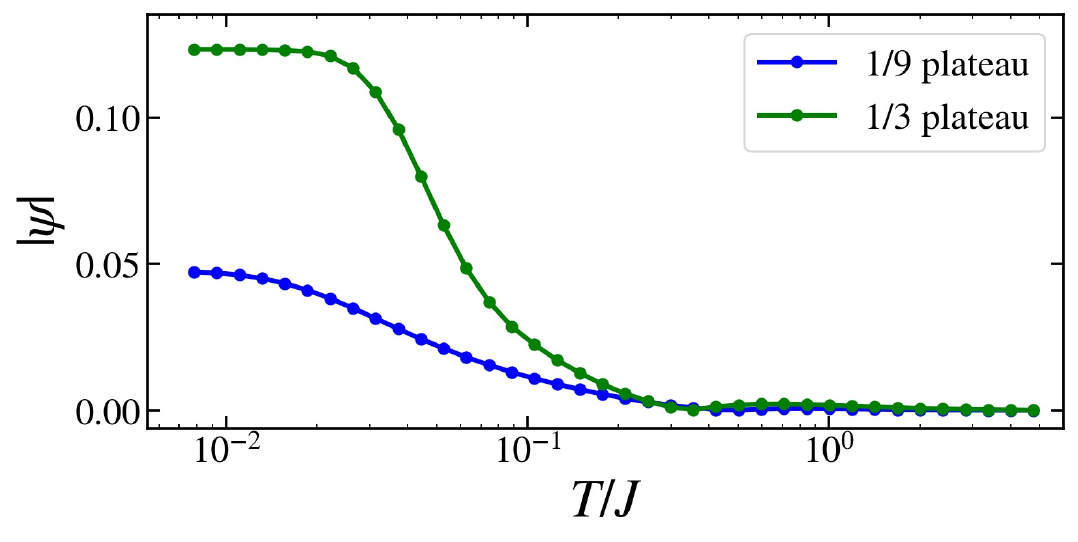}
\caption{ Temperature dependence of the magnitude of the three-sublattice symmetry-breaking diagnostic $|\psi|$ at $D_z/J=0.03$, computed from all-site sublattice averages. The blue and green curves correspond to the $1/9$ plateau ($h_z/J=0.325$) and the $1/3$ plateau ($h_z/J=1$), respectively.}
\label{fig:potts_order_parameter}
\end{figure}

\subsection{Potts-order-parameter diagnostic}

\label{sec:potts_diagnostic}
To clarify the origin of the sharper specific-heat peak around $T/J\simeq5\times10^{-2}$ at the $1/3$-plateau field in Fig.~\ref{fig:kxy_edge_plateaux}(b), we examine whether it is accompanied by a sublattice-selective modulation of the local magnetization.
Because the present open cylinder has finite circumference, any sharp ordering tendency is rounded into a crossover in our calculations.
If the specific-heat peak is associated with such a modulation, the local magnetization texture should develop a finite sublattice imbalance in the same temperature range.
To test this possibility, we use a three-sublattice Potts diagnostic~\cite{Sen2008},
\begin{equation}
\label{eq:potts_diagnostic}
\psi=\frac{m_0+\omega m_1+\omega^2 m_2}{3},\qquad \omega=e^{i2\pi/3}.
\end{equation}
Here, $0$, $1$, and $2$ denote the three kagome sublattices indicated in Fig.~\ref{fig:magcurve}(a). The quantity $m_\alpha$ ($\alpha=0,1,2$) is obtained by averaging $\langle \hat{S}_i^z\rangle_T$ over all sites assigned to sublattice $\alpha$. With this definition, finite $|\psi|$ measures the three-sublattice symmetry-breaking tendency of the local magnetization pattern, while $|\psi|\simeq0$ indicates an almost uniform local magnetization profile.
We emphasize that this diagnostic measures only the three-sublattice imbalance of the local magnetization. It does not by itself identify a particular valence-bond pattern, magnon-crystal state, or topological order.

Figure~\ref{fig:potts_order_parameter} shows that $|\psi|$ defined in Eq.~\eqref{eq:potts_diagnostic} is nearly zero at high temperatures and increases upon cooling. At the $1/3$-plateau field, this growth occurs around $T/J\simeq5\times10^{-2}$, the same temperature scale as the sharper specific-heat peak in Fig.~\ref{fig:kxy_edge_plateaux}(b). This indicates that the peak is accompanied by the crossover development of a three-sublattice local-magnetization modulation. The increase is much larger in the $1/3$ plateau, in line with the clearly developed low-temperature three-sublattice local magnetization pattern seen in the real-space maps above. In the $1/9$ plateau, $|\psi|$ also becomes finite but remains substantially smaller, so the same Potts diagnostic does not provide a comparable explanation of the low-temperature texture.

\begin{figure}[!tbp]
\centering  \includegraphics[width=\linewidth]{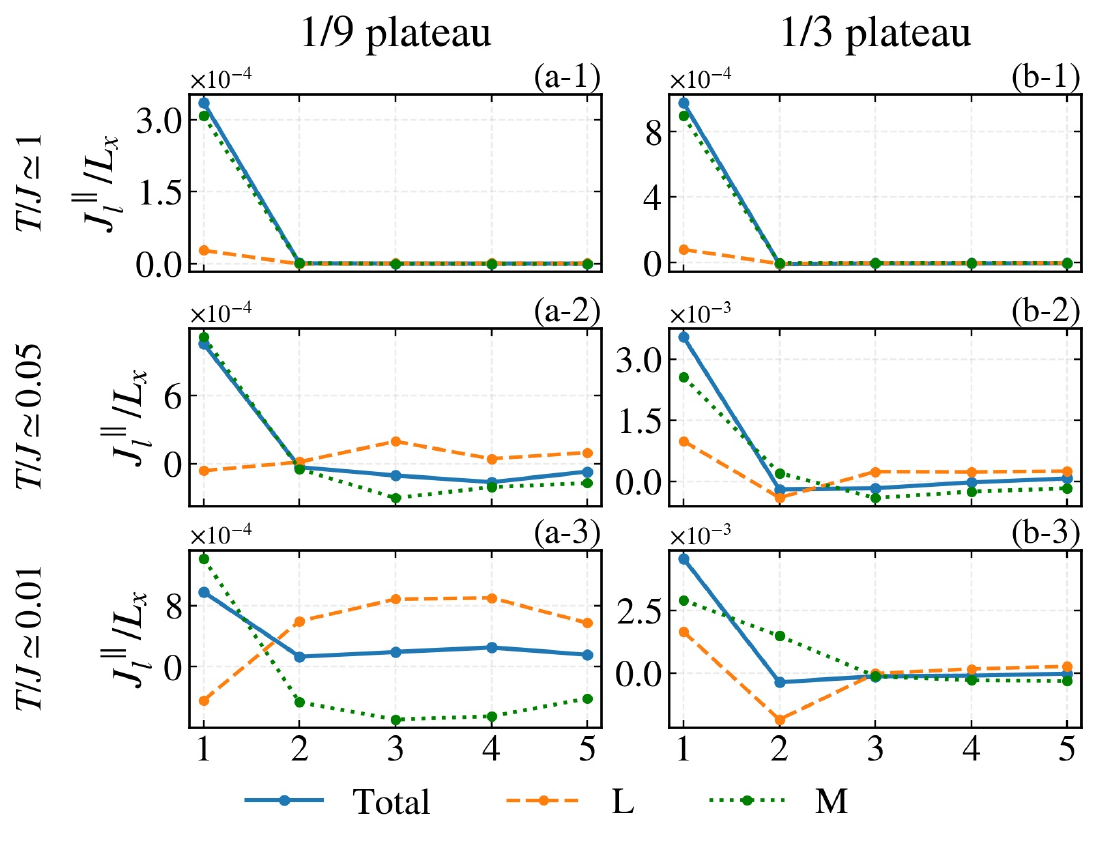}
  \caption{ 
Layer-resolved decomposition of the heat current, plotted as $J_{l}^\parallel/L_x$, into the $L$ (three-spin) and $M$ (two-spin) contributions for
(a) the $1/9$ plateau ($h_z/J=0.325$) and (b) the $1/3$ plateau ($h_z/J=1$) at $D_z/J=0.03$.
The blue solid curve shows the total current $J_{l}^\parallel/L_x$, while the orange dashed curve (L) and the green dotted curve (M) show $J^\parallel_{L,l}/L_x$ and $J^\parallel_{M,l}/L_x$, obtained by summing the corresponding three-spin and two-spin terms.
}
\label{LMthe}
\end{figure}

\subsection{Two- and three-spin contributions to the heat current}

\label{sec:heat_current_contributions}

The energy current operator $\hat{\bm{J}}_E$ in Eq.~\eqref{JE} naturally separates into three- and two-spin contributions originating from the $\hat{L}_{ijk}$ and $\hat{M}_{ij}$ terms in Eq.~\eqref{JE}, respectively.
To assess which contribution dominates the heat current for each line, we use the layer-resolved current $J_l^\parallel$ defined in Eq.~\eqref{Jl}.
For the Heisenberg part of the exchange, both terms take transparent forms. Substituting $J^{ij}_{\alpha\beta}=J\delta_{\alpha\beta}$ into Eq.~\eqref{eq:Mij}, the two-spin term reduces to $\hat{M}_{ij}=-2h_z\hat{j}^{\,s}_{ij}$, where $\hat{j}^{\,s}_{ij}$ is the spin-current operator defined through the continuity equation for the local magnetization, $d\hat{S}^z_i/dt=i[\hat{H},\hat{S}^z_i]=-\sum_{j}\hat{j}^{\,s}_{ij}$, which reduces to $\hat{j}^{\,s}_{ij}=J(\hat{\bm{S}}_i\times\hat{\bm{S}}_j)^z$ for the Heisenberg exchange. Similarly, the three-spin term in Eq.~\eqref{eq:Lijk} reduces to $\hat{L}_{ijk}=J^2\,\hat{\bm{S}}_i\cdot(\hat{\bm{S}}_j\times\hat{\bm{S}}_k)$, namely the scalar-spin-chirality operator on the three sites $(i,j,k)$, the same quantity examined on elementary triangles in Appendix~\ref{app:E}. The decomposition therefore diagnoses whether the heat current is carried by the spin current multiplied by $h_z$ or by chirality-type three-spin correlations.

Figure~\ref{LMthe} compares the layer-resolved decomposition for the $1/9$ plateau ($h_z/J=0.325$) and the $1/3$ plateau ($h_z/J=1$) at $T/J\simeq 1$, $0.05$, and $0.01$.
At high temperature ($T/J\simeq 1$), the total current $J^\parallel_{l}$ nearly coincides with $J^\parallel_{M,l}$ for both plateaus, while $J^\parallel_{L,l}$ remains close to zero for all $l$.
Thus, in this regime the heat current is almost entirely governed by the two-spin term $\hat{M}_{ij}$.

Upon cooling, the decomposition becomes strongly plateau dependent, although the term $\hat{M}_{ij}$ remains the largest contribution at the edge layer in both plateaus. In the $1/3$ plateau ($h_z/J=1$), both the $\hat{M}_{ij}$ and $\hat{L}_{ijk}$ contributions remain confined near the edge, and the inner-layer current is strongly suppressed down to the lowest temperature shown. The total heat current is thus predominantly the spin current multiplied by $h_z$. 
The confinement of the 
three-spin contribution \(J^\parallel_{L,l}\)
reflects the structure of the underlying chirality correlations: the layer-resolved current involves a vector-weighted sum of the three-spin correlators, and the nearly regular low-temperature chirality pattern in the $1/3$ plateau (Appendix~\ref{app:E}) yields largely cancelling contributions in the inner layers, consistent with the quasi-one-dimensional correlation pattern discussed above.

In the $1/9$ plateau ($h_z/J=0.325$), by contrast, $J^\parallel_{L,l}$ is significantly enhanced in the temperature range where the local magnetization profile changes and, at $T/J\simeq 0.01$, becomes comparable in magnitude to $J^\parallel_{M,l}$ over a broad range of $l$. Here the inhomogeneous chirality pattern (Appendix~\ref{app:E}) does not lead to such a cancellation and induces finite 
three-spin contribution \(J^\parallel_{L,l}\) 
in the interior. These results indicate that the low-temperature heat current in the $1/9$ plateau is not carried solely by excitations localized at the edge, and that chirality-type three-spin correlations extending into the bulk also contribute to $\tilde{\kappa}_{xy}$.

\subsection{\texorpdfstring{\prbAdded{Implications for kagome materials and candidate plateau states}}{Implications for kagome materials and candidate plateau states}}\label{sec:implications}

Our results also suggest possible implications for $\mathrm{YCu_3(OH)_{6+x}Br_{3-x}}$ and its deuterated analog $\mathrm{YCu_3(OD)_{6+x}Br_{3-x}}$, in which the $1/9$ and $1/3$ plateaus have been observed~\cite{Suetsugu2024,Jeon2024NatPhys,Zheng2025PRX}. The $1/9$ plateau has recently been reported also in the anisotropic kagome magnet Y-kapellasite~\cite{Chatterjee2026}, and ultrahigh-field magnetization measurements on the deuterated compound have extended the plateau sequence up to the $5/9$ plateau~\cite{Hayashi2026}. The $1/3$ plateau has also been established in In-kapellasite, where NMR measurements identified a spin gap within the plateau~\cite{Kato2024,Kato2025JPSJ}. If the plateau states realized in these materials are close to those found in the present calculations, the bulk thermodynamic quantities are expected to show clearly different temperature scales in the two plateau regimes. Upon cooling, the bulk magnetization approaches the plateau value and the specific heat develops its dominant peak around $T/J\simeq5\times10^{-2}$ in the $1/3$ plateau, whereas the corresponding structures appear at the lower scale $T/J\sim10^{-2}$ in the $1/9$ plateau.

The thermal Hall response is expected to reflect the same contrast. It becomes appreciable at different temperature scales in the two plateau regimes and may exhibit opposite signs. For the $1/3$ plateau, the edge localization supports interpreting $\tilde{\kappa}_{xy}$ as an estimate of the thermal Hall conductivity $\kappa_{xy}$. For the $1/9$ plateau, by contrast, the current extends into the inner layers at low temperatures, so the relation between $\tilde{\kappa}_{xy}$ and the bulk thermal Hall conductivity is less direct, and the expected positive response should be taken as a qualitative rather than a quantitative prediction. These materials may also contain lattice distortions, further-neighbor exchange interactions, and other perturbations not included in the present model. Nevertheless, the same qualitative contrast may be expected when nearest-neighbor kagome physics remains dominant and the plateau states are similar to those obtained here.

Finally, we comment on the relation of the present results to other proposed microscopic plateau states.
Although these finite-cylinder diagnostics do not uniquely identify the thermodynamic plateau states, the contrasting behavior of the two channels, an edge-confined current predominantly carried by the two-spin term in the $1/3$ plateau and a three-spin chirality contribution extending into the bulk in the $1/9$ plateau, can serve as benchmarks for comparing spin-liquid, chiral, and valence-bond-crystal candidate scenarios. In particular, in the low-temperature limit, $\kappa_{xy}/T$ should vanish for nonchiral gapped plateau states, whereas a chiral topological plateau state would exhibit a quantized value proportional to its chiral central charge~\cite{Kitaev2006AnnPhys,He2024PRL,Maity2025PRB}. The temperatures reached in this study do not access this asymptotic regime, and clarifying the low-temperature limit remains an important future problem.

Because the microscopic nature of the plateaus remains unsettled and finite-cylinder thermal currents can be sensitive to boundary conditions and cylinder geometry, the present calculation should not be viewed as establishing a universal thermal-current signature for all possible plateau states; alternative plateau states may exhibit qualitatively different behavior.
{Nevertheless, in situations where plateau states similar to those found on the present cylinder are stabilized, the finite-temperature thermal Hall-current behavior identified here is expected to serve as a characteristic signature of those states.}

\section{Conclusion}\label{sec:conclusion}

In this work, we investigated thermodynamic properties and thermal Hall currents of the spin-$1/2$ KAFM in a magnetic field with out-of-plane DM interactions around the $1/9$ and $1/3$ plateaus. Our main finding is that the $1/9$ and $1/3$ magnetization plateaus exhibit distinct finite-temperature behavior. The {bulk magnetization} and specific heat show different cooling scales: the $1/3$ plateau develops a sharper specific-heat peak at a higher temperature scale, whereas the $1/9$ plateau retains lower-temperature structure.

The layer-resolved current profiles provide an additional distinction between the two plateau regimes. In the $1/3$ plateau, the current remains edge localized over the temperature window studied here. In the $1/9$ plateau, the current is edge dominated at higher temperatures but spreads into inner layers upon cooling. The local-magnetization and spin-correlation maps show a corresponding difference. The $1/3$ plateau develops a strongly anisotropic correlation pattern on the present cylinder geometry, while the $1/9$ plateau exhibits a more inhomogeneous and less anisotropic low-temperature local magnetization texture. The decomposition of the heat-current operator is consistent with this contrast. At high temperature the two-spin (spin-current) contribution dominates in both plateaus, whereas at low temperature the three-spin (chirality) contribution is enhanced and extends into the bulk in the $1/9$ plateau but remains confined near the edge in the $1/3$ plateau.

\begin{acknowledgments}

\prbAdded{We thank M.~Yamashita and H.~Takeda for sharing their unpublished experimental data with us.}
This work was financially supported by Grants-in-Aid for
Scientific Research (KAKENHI) (Grant Nos. JP23H03818, JP23K13055
and JP26K00652). TM was supported by JST FOREST JPMJFR236N.
Numerical calculations were performed using the facilities of the Supercomputer Center, The Institute for Solid State Physics,
The University of Tokyo (ISSPkyodo-SC-2024-Cb-0047, 2025-Ca-0087, 2025-Cb-0030, 2026-Ca-0078).
YN, SM and TO are supported by the Center of Innovations for Sustainable Quantum AI (JST Grant Number JPMJPF2221).

\end{acknowledgments}

\section*{Author contributions}

Y.N. performed the numerical calculations. T.O. provided the numerical code used in the calculations. Y.N., K.I., S.M., T.M., Y.Y., and T.O. discussed and interpreted the results and contributed to the preparation of the manuscript.

\section*{Data and code availability}

The numerical data supporting the findings of this study,
including the source data underlying all figures, are available
from the corresponding author upon reasonable request.

The custom code used to generate and analyze the numerical results
is available from the corresponding author upon reasonable request.

\appendix

\section{Comparison between DMRG and XTRG}
\label{app:A}

\begin{figure}[!tbp]
  \centering
  \includegraphics[width=0.92\linewidth]{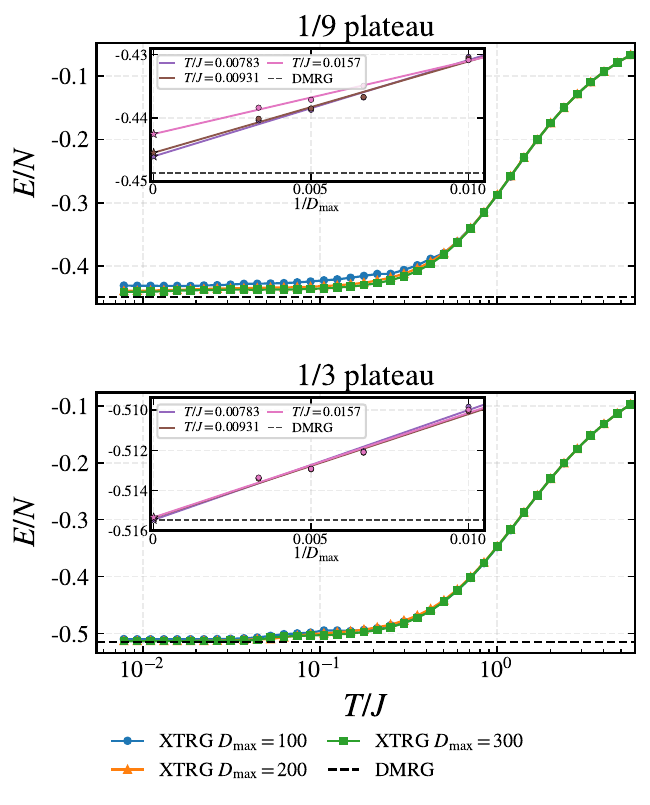}
  \caption{Comparison of the energy per site $E/N$ obtained by XTRG and DMRG at $D_z/J=0.03$. The upper and lower plots correspond to $h_z/J=0.325$ and $1.0$, i.e., the $1/9$ and $1/3$ plateau regimes, respectively. The colored curves show XTRG results as functions of temperature $T/J$ for several maximum bond dimensions $D_{\rm max}$, while the dashed black lines indicate the zero-temperature DMRG energies obtained with $D_{\rm max}=2000$. The insets show bond-dimension extrapolations of the low-temperature XTRG energy in $1/D_{\rm max}$; the different inset colors distinguish representative low temperatures. The extrapolated XTRG energies approach the DMRG benchmark, while a visible finite-$D_{\rm max}$ dependence remains at the lowest temperatures.}
  \label{fig:bond_dimension_extrapolation}
\end{figure}

To benchmark the finite-temperature XTRG calculation, we compare in Fig.~\ref{fig:bond_dimension_extrapolation} the energy per site $E/N$ obtained by XTRG with the zero-temperature DMRG result for the same system, where $E=\braket{\hat{H}}_T/J$. As the temperature is lowered, the XTRG energy smoothly approaches the DMRG value. The insets provide a more quantitative assessment of the bond-dimension dependence. At several representative low temperatures, i.e., $T/J \sim 0.008$, 0.009 and 0.016, $E/N$ varies nearly linearly with $1/D_{\rm max}$, and the extrapolated values in the $1/D_{\rm max}\to0$ limit lie close to the DMRG benchmark, especially for the case of the 1/3 plateau. This result indicates that the energy gap on the 1/3 plateau is sufficiently large in the low-temperature regime, so that the Gibbs state obtained by XTRG agrees with the ground state obtained by DMRG. In contrast, on the 1/9 plateau, $E/N$ depends on temperature. As already seen in the specific heat shown in Fig.~\ref{fig:kxy_edge_plateaux}(b) the entropy is not yet sufficiently small at this temperature scale, and hence the XTRG Gibbs state also contains contributions from excited states. As a result, the converged value in the $1/D_{\rm max}\to0$ limit deviates from the DMRG energy, but the magnitude of the deviation is still of the order of the thermal energy scale. This comparison supports the reliability of the XTRG Gibbs state for the thermodynamic and thermal-current trends discussed in the main text.

\section{Spline fitting and numerical differentiation}
\label{app:spline}

For the numerical derivatives in Fig.~\ref{fig:kxy_edge_plateaux}, we set $t=T/J$ and fit the data as functions of $u=\log t$ using cubic smoothing splines implemented in SciPy~\cite{Virtanen2020SciPy}. For the first-layer current, the fitted function $S_J(u)$ for $J_1^\parallel/L_x$ uses
\begin{equation}
\begin{aligned}
s_J&=s_J^{(0)}N_J\sigma_J^2,\qquad s_J^{(0)}=2\times10^{-2},\\
\sigma_J&=\frac{1.4826}{\sqrt{2}}\,{\rm MAD}(\Delta j),
\end{aligned}
\end{equation}
where $N_J$ is the number of temperature points. Here, the data are ordered by increasing temperature, $j_i=(J_1^\parallel/L_x)_i$, $\Delta j_i=j_{i+1}-j_i$, and ${\rm MAD}(\Delta j)=\operatorname{median}_i|\Delta j_i-\operatorname{median}_k(\Delta j_k)|$.
The plotted derivative is with respect to $t$, not to $\log T$:
\begin{equation}
\tilde{\kappa}_{xy}(t)
=\frac{dS_{J}}{dt}
=\frac{1}{t}\frac{dS_J}{du}.
\end{equation}

Specific heat is obtained in a similar way from a cubic spline $S_E(u)$ fitted to $E/N$:
\begin{equation}
C(t)=\frac{dS_{E}}{dt}
=\frac{1}{t}\frac{dS_E}{du}.
\end{equation}
The energy-fit smoothing parameter is
\begin{equation}
\begin{aligned}
s_E&=s_E^{(0)}N_E\sigma_E^2,\qquad s_E^{(0)}=3\times10^{-3},\\
\sigma_E&=\frac{1.4826}{\sqrt{2}}\,{\rm MAD}(\Delta e),
\end{aligned}
\end{equation}
where $N_E$ is the number of energy data points. Here, $e_i=(E/N)_i$, $\Delta e_i=e_{i+1}-e_i$.

The shaded regions in Fig.~\ref{fig:kxy_edge_plateaux} are obtained by repeating the fits with smoothing multipliers
\[
0.1,\ 0.3,\ 0.5,\ 1.0,\ 1.5,\ 2.0,\ 3.0
\]
applied to $s_J^{(0)}$ or $s_E^{(0)}$ and taking the pointwise envelopes.

\section{Finite-size dependence of the normalized magnetization with open boundaries}
\label{app:finite_size}

\begin{figure}[!tbp]
  \centering
  \includegraphics[width=0.99\linewidth]{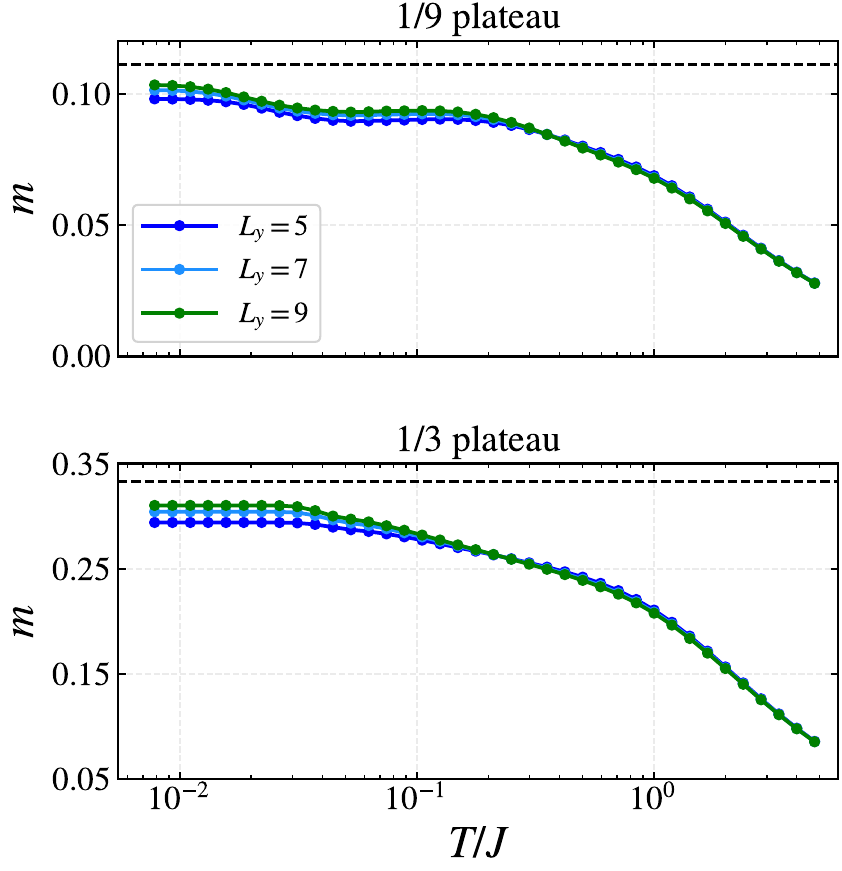}
  \caption{Temperature dependence of the normalized magnetization $m$ [Eq.~\eqref{mm}] at representative magnetic fields inside the $1/9$ (top) and $1/3$ (bottom) plateau regions. Results are shown for kagome cylinders with fixed circumference $L_x=6$ and different cylinder width $L_y$; the temperature axis is logarithmic. Horizontal dashed lines indicate the ideal plateau values $1/9$ and $1/3$.}
  \label{MT_plateaus}
\end{figure}

To assess finite-size effects, we compare the normalized magnetization $m$ in Eq.~\eqref{mm} for several values of $L_y$ at fixed circumference $L_x=6$ in Fig.~\ref{MT_plateaus}. Unlike $m_{\rm bulk}$, $m$ is evaluated throughout the cylinder and therefore includes contributions from the open edges. In both the $1/9$ and $1/3$ plateau regimes, increasing the cylinder width $L_y$ systematically reduces the relative influence of the open boundaries, so that $m$ approaches the corresponding bulk plateau values, $1/9$ and $1/3$.

\section{\texorpdfstring{Layer-current localization at $D_z/J=0.1$}{Layer-current localization at Dz/J=0.1}}
\label{app:C}

\begin{figure}[!tbp]
  \centering
  \includegraphics[width=0.98\linewidth]{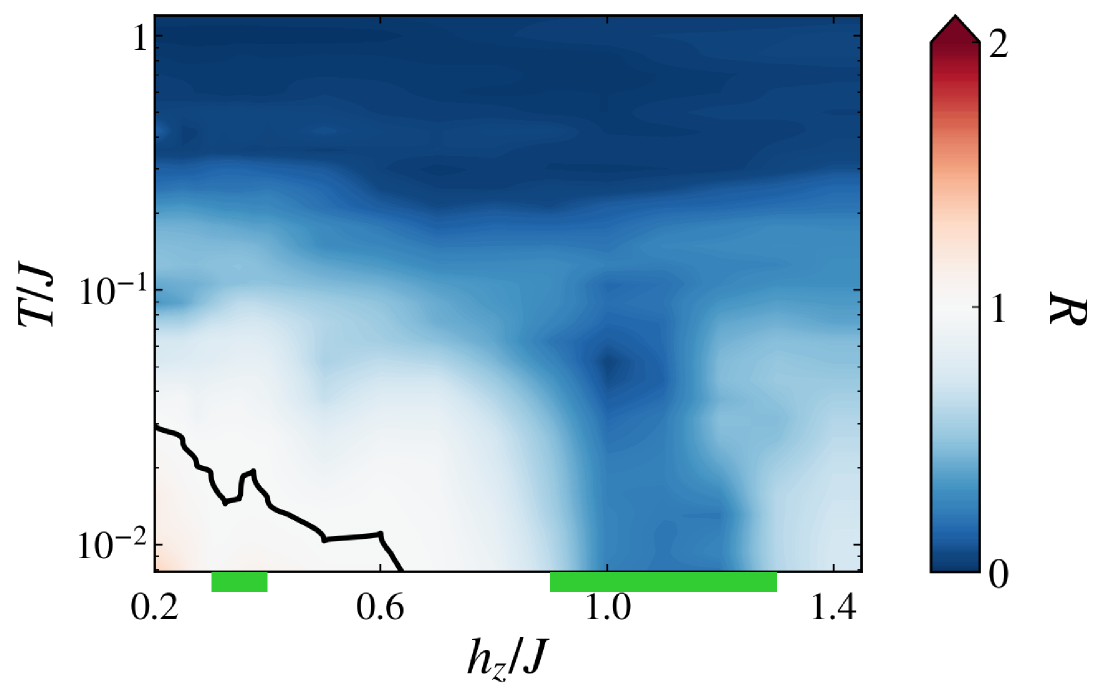}
  \caption{Localization ratio $R$ defined in Eq.~\eqref{eq:line_current_ratio} at $D_z/J=0.1$. The green bars mark the reference field windows of the $1/9$ and $1/3$ plateau regions for $D_z/J\lesssim0.03$, $0.3\lesssim h_z/J\lesssim0.4$ and $0.9\lesssim h_z/J\lesssim1.3$.}
  \label{dz01}
\end{figure}

Figure~\ref{dz01} shows the corresponding localization information for the larger DM coupling $D_z/J=0.1$. Compared with Fig.~\ref{fig:line1_ratio_map}(a), the low-temperature region is less strongly dominated by the first layer over much of the displayed field range.

\section{Specific heat}
\label{app:D}

\begin{figure}[!tbp]
  \centering
  \includegraphics[width=0.88\linewidth]{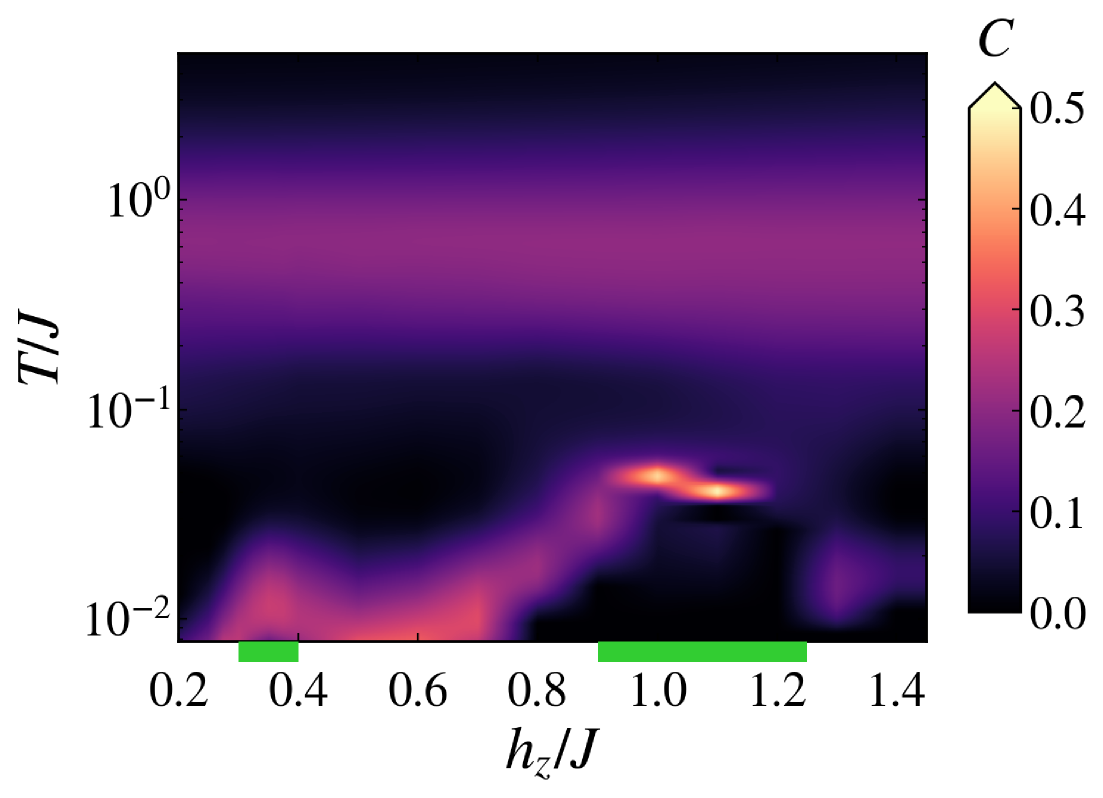}
  \caption{Color map of the specific heat $C$ at $D_z/J=0.03$ as a function of magnetic field $h_z/J$ and temperature $T/J$. While the specific heat exhibits a peak near $T/J \sim O(1)$ over a broad, magnetic-field-independent high-temperature region, pronounced field-dependent features emerge at low temperatures. In particular, the low-temperature enhancement of $C$ appears at a lower temperature scale in and around the $1/9$ plateau regime than in the $1/3$ plateau regime.}
  \label{shfig}
\end{figure}

Figure~\ref{shfig} shows the color map of the specific heat $C$ at $D_z/J=0.03$. At high temperatures, the specific heat is dominated by a broad, nearly field-independent ridge around $T/J\sim O(1)$. By contrast, at lower temperatures the map develops pronounced field-dependent structures. In particular, enhanced low-temperature weight appears in and around the $1/9$-plateau regime already at $T/J\sim 10^{-2}$, whereas in the $1/3$-plateau regime the dominant low-temperature feature is shifted to a higher temperature scale. This contrast is consistent with the temperature cuts in Fig.~\ref{fig:kxy_edge_plateaux}(b), where the $1/9$ plateau ($h_z/J=0.325$) shows pronounced low-temperature specific-heat features at a lower temperature than the dominant low-temperature peak in the $1/3$ plateau ($h_z/J=1$). This supports the conclusion that the two plateau regimes are governed by different low-energy scales.

\section{Scalar spin chirality}
\label{app:E}

\begin{figure*}[!t]
  \centering
  \includegraphics[width=0.9\linewidth]{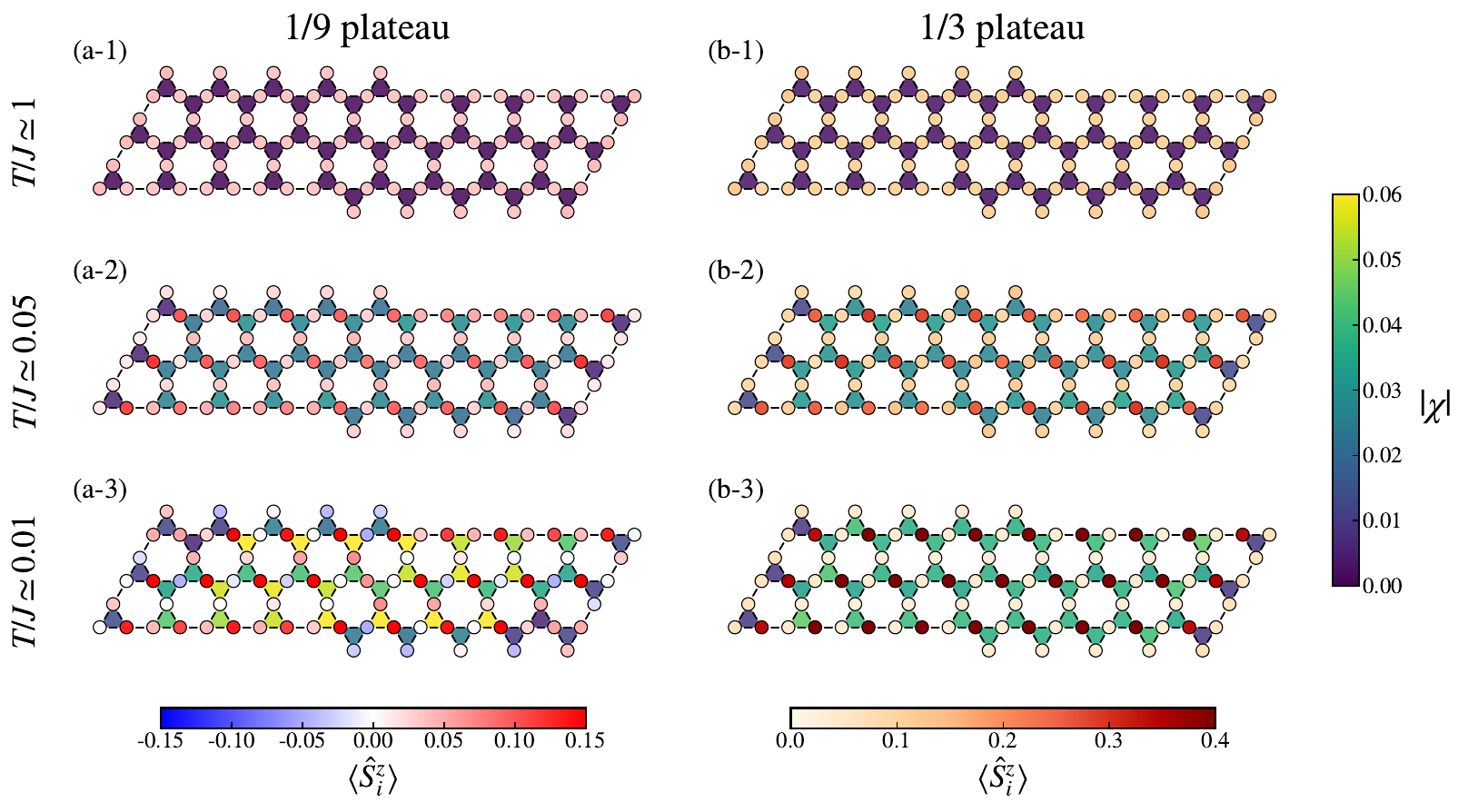}
  \caption{Temperature dependence of the site-resolved local magnetization and scalar spin chirality in the $1/9$ and $1/3$ magnetization plateaus with $D_z/J=0.03$. Figures~\ref{fig:chirality_maps}(a-1)--(a-3) and \ref{fig:chirality_maps}(b-1)--(b-3) show maps of local magnetization $\langle \hat{S}_i^z\rangle_T$ on the cylinder at $T/J\simeq1$, $0.05$, and $0.01$ (top to bottom). Filled triangles are colored according to the magnitude of the local scalar chirality on each elementary triangle, as indicated by the color bar on the right. The scalar chirality $\chi$ is negative on all elementary triangles shown.}
  \label{fig:chirality_maps}
\end{figure*}

To further characterize the real-space structure of the plateau states, we examine the local scalar chirality on each elementary triangle,
\begin{equation}
\chi_{ijk}
= \bigl\langle \hat{\bm S}_i \cdot (\hat{\bm S}_j \times \hat{\bm S}_k) \bigr\rangle_T,
\label{eq:scalar_chirality}
\end{equation}
where $(i,j,k)$ are taken in a fixed orientation around the triangle.
In Fig.~\ref{fig:chirality_maps}, we show its magnitude $|\chi_{ijk}|$ together with the site-resolved local magnetization.
With the fixed orientation used in Eq.~\eqref{eq:scalar_chirality}, the signed scalar chirality is negative on all elementary triangles shown in Fig.~\ref{fig:chirality_maps}; therefore the magnitude plot retains the spatial information relevant here while avoiding a redundant uniform sign.
The $1/3$ plateau exhibits a robust low-temperature pattern of finite $|\chi_{ijk}|$.
By contrast, in the $1/9$ plateau, $|\chi_{ijk}|$ develops a more spatially inhomogeneous low-temperature distribution and does not form a comparably regular pattern. This behavior is consistent with the more complex local magnetization texture and successive changes upon cooling discussed in the main text.

\onecolumngrid

\clearpage

\twocolumngrid

\bibliography{references}

\end{document}